\documentclass{aastex701}
\usepackage{xcolor}
\newcommand{\repourl}{\url{https://github.com/gioelecerati/OrbitSift}}

\newcommand{\est}{\textsuperscript{[E]}}%
\newcommand{\nscdr}{NSC~DR2}
\newcommand{\os}{\textsc{OrbitSift}}
\newcommand{\cmd}[1]{\texttt{#1}}
\providecommand{\okina}{\textquoteleft}

\begin{document}

\title{OrbitSift: Linking, Vetting and Archival Extension of Outer Solar System Orbits from Single-Night Catalogue Detections}

\author[0009-0002-5933-3806]{Gioele Cerati}
\affiliation{Independent researcher, Italy}
\email{gioele@cerati.org}

\begin{abstract}
I describe \os, a Python package that searches public archival catalogues for slow-moving outer Solar System objects. It links single-night detections of the NOIRLab Source Catalog DR2 across nights, within a season with a bound orbit model and exact observer parallax and across years with a seed-and-grow linker under a frozen rule, removes chance alignments with vetoes calibrated on known objects, fits barycentric orbits with sampled uncertainties, searches the catalogue and the DECam image archive for further detections, recovers designated objects with short or old arcs, extends short arcs with images from other archives by stacking along orbit clones against control tracks, checks identity against known objects at their own epochs, tests dynamical classes by $N$-body integration, and writes observation files in the ADES format for a human to review and submit. Every stage is a command with a machine-readable output and explicit verdicts, and every outbound request is classified by what it reveals about the target. On designated objects in 14 public tiles, chosen from JPL predictions before the linker ran, it links 15 of 18 linkable trans-Neptunian objects at 25--96~au, 9 of which also pass the offline vetoes; in rotated controls covering 40.6~deg$^2$, 0.30 false links per deg$^2$ survive, none with five or more nights. Orbits from multi-year archival arcs agree with JPL to a median $|\Delta a|/a$ of 0.01\%. From a 27-day arc of the Centaur 2015~BH$_{518}$, the arc-extension stage adds 10 nights with no false point and brings $|\Delta a|/a$ from 2.0\% to 0.006\%; its false-positive rate on control arcs is not yet measured, so its verdict is called ``consistent''. In 126{,}000 injected orbits the multi-year rule recovers retrograde objects as often as their prograde twins at equal sky coverage. Run on a main-belt regime with the same fitting code, a tracklet linker recovers 99.2\% of linkable known asteroids in a pilot and keeps pure chance links to 3.7\% of real links in shifted controls. Detections that the catalogue lost to the Community Pipeline's transient mask can be recovered from the mask itself, at the cost of poorer centroids. The package is built to be run by AI agents as well as by people: every command writes one JSON document with an explicit verdict and a fixed exit code, reports in a dry run what it would download, does not recompute finished outputs, and is also exposed as tools of an optional Model Context Protocol server; rules for agents, including that nothing is ever submitted, ship with the code. The survey that used the code is described in a companion paper.
\end{abstract}

\keywords{Trans-Neptunian objects (1705) --- Astrometry (80) --- Orbit determination (1175) --- Sky surveys (1464) --- Astronomy software (1855) --- AI agents --- Model Context Protocol}

\section{Introduction}\label{sec:intro}

A trans-Neptunian object (TNO) moves a few arcseconds per hour, so within one night it is indistinguishable from a static faint source and is recognised only when detections from several nights are connected by an orbit. Dedicated surveys solve this problem with cadences designed for linking and with characterised detection efficiencies \citep{bannister2018,bernardinelli2020,bernardinelli2022,trilling2024}. Much public wide-field imaging, however, was taken for unrelated programmes, with irregular cadence. The NOIRLab Source Catalog DR2 \citep[\nscdr;][]{nidever2021} lists the detections of all public exposures of DECam \citep{flaugher2015} and two other NOIRLab cameras up to 2019 and groups repeated detections of one position into objects; a distant mover appears in it as a set of unrelated objects, one per night.

\os\ is the code that turns such single-night objects into orbits, removes the chance alignments that dominate any multi-night link list drawn from a large catalogue, and then looks for the object on images that the link did not use. It was written for, and used in, the archival search of \citet{cerati2026survey}, which reports the candidates, their evidence classes, the held-out tests of its multi-year linker and the survey-level completeness. This paper describes the software: the algorithms as implemented, the interfaces, the validation that can be regenerated from public data, measurements of the method that the survey paper does not contain, and the limits that are known. It has also been used to extend, with archival DECam detections, the arcs of weeks to months with which the Vera C.\ Rubin Observatory \citep{ivezic2019} reports its first distant discoveries \citep{cerati2026rubin}. It does not repeat the results of either paper; where a measurement was made only in the survey, it is cited as such.

\subsection{Related work}\label{sec:related}
Linking algorithms for moving objects differ mainly in what they assume about the input. \citet{bernstein2000} introduced the parametrisation of a distant orbit by its inverse distance and tangent-plane motion that \os\ uses for linking. HelioLinC \citep{holman2018} transforms tracklets to heliocentric positions under trial distances and clusters them; THOR \citep{moeyens2021} propagates detections along test orbits and clusters them without requiring intra-night tracklets; \citet{ruch2026} cluster individual detections propagated to a common epoch over a spherical-orbit basis. The Dark Energy Survey searches \citep{bernardinelli2020,bernardinelli2022} combined a dedicated linker with orbit fitting, sub-threshold significance tests and a measured selection function; the multi-year mode of \os\ follows their seed-and-grow structure. Shift-and-stack codes such as KBMOD \citep{whidden2019} search pixels along trial motions rather than catalogue detections, reaching fainter objects in fields with many exposures. On the archival side, \citet{fasbender2021} searched NSC~DR1 for moving-object tracklets without fitting outer Solar System orbits, and SSOIS \citep{gwyn2012} lists archival exposures that may contain a moving object.

\os\ differs from these in scope rather than in a single algorithm: it accepts one detection per night, with no intra-night tracklet; it operates tile by tile on a public catalogue through rate-limited web services, so that a laptop can run it; and it carries a candidate from the link to an observation file through vetoes, image-level tests and archival extension, each with a control run designed to measure what it lets through. It is also meant to be driven by AI agents: each command returns a machine-readable result with an explicit verdict, refuses by default every request that would reveal a target, and never submits anything, so that an agent can run a search end to end while a person keeps the decisions (Section~\ref{sec:aiagents}). Table~\ref{tab:compare} compares the tools that overlap with \os, as described in their papers and documentation.

\providecommand{\ccA}[1]{\parbox[t]{0.09\textwidth}{\raggedright #1\strut}}
\providecommand{\ccB}[1]{\parbox[t]{0.125\textwidth}{\raggedright #1\strut}}
\providecommand{\ccC}[1]{\parbox[t]{0.115\textwidth}{\raggedright #1\strut}}
\providecommand{\ccD}[1]{\parbox[t]{0.11\textwidth}{\raggedright #1\strut}}
\providecommand{\ccE}[1]{\parbox[t]{0.08\textwidth}{\raggedright #1\strut}}
\providecommand{\ccF}[1]{\parbox[t]{0.15\textwidth}{\raggedright #1\strut}}
\providecommand{\ccG}[1]{\parbox[t]{0.145\textwidth}{\raggedright #1\strut}}
\providecommand{\ccH}[1]{\parbox[t]{0.08\textwidth}{\raggedright #1\strut}}
\begin{table*}
\centering
\scriptsize
\setlength{\tabcolsep}{2.5pt}
\caption{Software that overlaps with \os, as described in its papers and documentation\label{tab:compare}}
\begin{tabular}{llllllll}
\hline\hline
Tool & Function & Input & Population & Multi-year & False-link control & Data used or supported & Code, licence \\
\hline
\multicolumn{8}{l}{\emph{Linking}} \\
\ccA{Pan-STARRS MOPS} & \ccB{tracklets, linking, orbits, attribution, precovery} & \ccC{intra-night tracklets of 2--4 detections} & \ccD{all populations} & \ccE{no (7--14~d)} & \ccF{orbit rms limit; synthetic detections; human review} & \ccG{Pan-STARRS1} & \ccH{GPL-2, on request} \\
\ccA{HelioLinC} & \ccB{linking, orbits} & \ccC{intra-night tracklets} & \ccD{main belt, NEOs tested} & \ccE{no (30-d windows)} & \ccF{orbit fits; purity on labelled MPC data} & \ccG{MPC Isolated Tracklet File} & \ccH{n/a} \\
\ccA{HelioLinC3D (Rubin)} & \ccB{linking, orbits, attribution} & \ccC{DIASource tracklets} & \ccD{1.5--9.8~au hypotheses in production} & \ccE{no (14~d)} & \ccF{Keplerian fit of every link; overlap purification} & \ccG{Rubin; ATLAS} & \ccH{BSD-3 (heliolinx)} \\
\ccA{THOR} & \ccB{linking, orbits} & \ccC{single detections; no tracklets} & \ccD{$a>1.7$~au} & \ccE{no (2-week tests)} & \ccF{orbit-determination filter; injected false detections} & \ccG{ZTF; simulated LSST} & \ccH{BSD-3} \\
\ccA{DES TNO search} & \ccB{linking, orbits, image significance test} & \ccC{single-epoch transient catalogue} & \ccD{30--2500~au} & \ccE{yes (6 seasons)} & \ccF{sub-threshold significance on images; fakes injected in catalogue} & \ccG{DES} & \ccH{n/a} \\
\ccA{Ruch et al.} & \ccB{linking} & \ccC{single detections; no tracklets} & \ccD{TNOs} & \ccE{no (one season)} & \ccF{injected fakes; non-detection test; stacking; visual check} & \ccG{DES SN fields} & \ccH{n/a} \\
\ccA{CANFind} & \ccB{tracklets, short tracks} & \ccC{catalogue measurements} & \ccD{all, by motion} & \ccE{no} & \ccF{synthetic and fake tracklets} & \ccG{NSC~DR1} & \ccH{public, no licence file} \\
\ccA{KBMOD} & \ccB{shift-and-stack detection} & \ccC{images} & \ccD{slow movers (KBOs)} & \ccE{no$^{a}$} & \ccF{light-curve and stamp filters, CNN; injected objects} & \ccG{DECam (HiTS, DEEP)} & \ccH{BSD-2} \\
\multicolumn{8}{l}{\emph{Orbit determination}} \\
\ccA{Find\_Orb} & \ccB{orbits, ranging, Monte Carlo} & \ccC{MPC 80-column, ADES} & \ccD{asteroids, comets, satellites} & \ccE{---} & \ccF{residual limit; blunder handling} & \ccG{---} & \ccH{GPL-2$^{b}$} \\
\ccA{OpenOrb} & \ccB{orbits, ranging, MCMC, ephemerides} & \ccC{MPC and DES formats} & \ccD{NEOs to TNOs} & \ccE{---} & \ccF{sampled orbit PDFs} & \ccG{---} & \ccH{GPL-3} \\
\ccA{OrbFit} & \ccB{orbits, ephemerides, close approaches} & \ccC{n/a} & \ccD{asteroids} & \ccE{---} & \ccF{n/a} & \ccG{---} & \ccH{GPL} \\
\ccA{fit\_radec} & \ccB{orbits with uncertainties} & \ccC{astrometry} & \ccD{$\gtrsim10$~au} & \ccE{---} & \ccF{bound-orbit prior} & \ccG{---} & \ccH{source online, licence n/a} \\
\multicolumn{8}{l}{\emph{Archival image and catalogue search}} \\
\ccA{SSOIS} & \ccB{lists images that may hold an object} & \ccC{name, arc or elements} & \ccD{all} & \ccE{---} & \ccF{footprint test only} & \ccG{$\sim$75 million images (CFHT, Subaru, PS1, ESO, NOAO and others)} & \ccH{web service; code n/a} \\
\ccA{CATCH} & \ccB{lists images, cutouts} & \ccC{name or fixed position} & \ccD{comets, asteroids} & \ccE{---} & \ccF{no detection test} & \ccG{ATLAS, CSS, LONEOS, NEAT, PS1, SkyMapper, Spacewatch} & \ccH{BSD-3} \\
\ccA{precovery} & \ccB{catalogue precovery} & \ccC{orbit; HEALPix-indexed detections} & \ccD{any} & \ccE{---} & \ccF{angular tolerance only} & \ccG{user-indexed catalogues} & \ccH{BSD-3} \\
\multicolumn{8}{l}{\emph{This work}} \\
\ccA{\os} & \ccB{linking, vetting, orbits, precovery, image tests, arc extension, identity, ADES} & \ccC{single-night catalogue detections; no tracklets} & \ccD{8--1500~au (season), 80--3000~au (years); main belt in a pilot} & \ccE{yes ($\geq7$ nights, $>183$~d)} & \ccF{rotated or shifted-sky controls per stage; 96 control tracks in extension, whose false rate is not measured} & \ccG{\nscdr, DECam CCDs; extension: CADC, ESO, MAST, SDSS, ING; HSC via the user's SMOKA request} & \ccH{BSD-3; private, release planned} \\
\hline
\end{tabular}
\par\smallskip
\begin{minipage}{\textwidth}\scriptsize
\textsc{Note}---References: MOPS, \citealt{denneau2013}; HelioLinC, \citealt{holman2018}; HelioLinC3D, \citealt{rubinssp,heliolinx,cornwall2025}; THOR, \citealt{moeyens2021}; DES, \citealt{bernardinelli2020,bernardinelli2022}; \citealt{ruch2026}; CANFind, \citealt{fasbender2021}; KBMOD, \citealt{whidden2019,smotherman2021}; Find\_Orb, \citealt{findorb}; OpenOrb, \citealt{granvik2009}; OrbFit, \citealt{orbfit}; fit\_radec, \citealt{bernstein2000}; SSOIS, \citealt{gwyn2012}; CATCH, \citealt{catch}; precovery, \citealt{precovery}. Entries are as stated in these papers, documentation and repositories (read November 2026); n/a: not stated there; ---: not applicable. Populations are those stated or tested, not limits of the methods. The table compares functions, not performance: recall, purity and speed have not been compared on common data. Unlike KBMOD, \os\ does not search pixels for objects below the catalogue limit (about $V=23$--23.5 for \nscdr); unlike Rubin's pipeline, it does not process an alert stream in production; it needs no intra-night tracklets, but at least four nights in a season, or seven over more than 183~days for the multi-year rule.
$^{a}$~Multi-year links of KBMOD detections were made with a separate linker \citep{smotherman2024}.
$^{b}$~Commercial use requires permission from Project Pluto.
\end{minipage}
\end{table*}

\section{Design overview}\label{sec:design}

\begin{figure}[tb]
\centering\includegraphics[width=\textwidth]{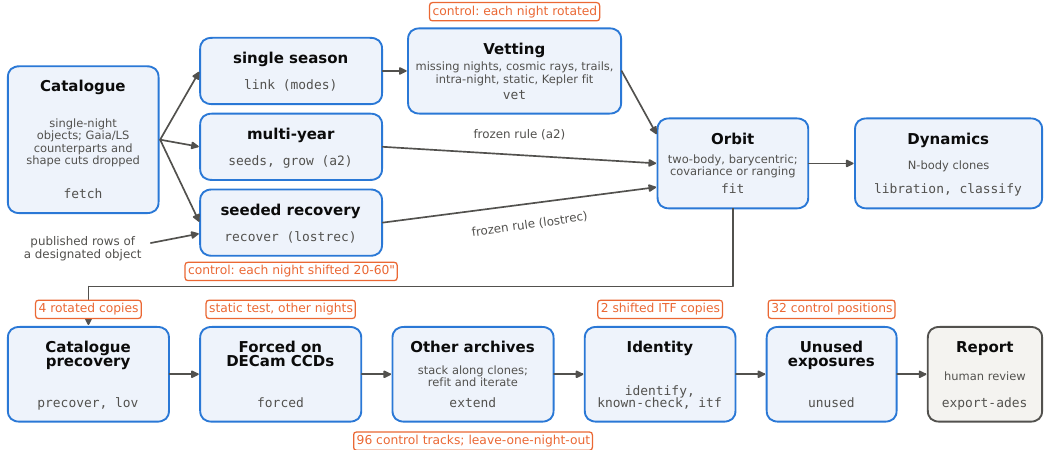}
\caption{The stages of \os\ and the commands that run them. Arrows show which outputs feed which stage. Single-season links go through the vetoes of Section~\ref{sec:vet}; the multi-year and seeded-recovery stages apply their own frozen rules and pass straight to the orbit fit. The orange labels mark where a control enters: nights rotated about the tile centre in the offline validation of the single-season linker (Section~\ref{sec:falselinks}), nights shifted rigidly by 20--$60''$ for the multi-year and recovery stages, four rotated copies of the catalogue for \cmd{lov}, the static test on frames of other nights for \cmd{forced}, 96 control tracks and the leave-one-night-out test for \cmd{extend}, two shifted copies of the Isolated Tracklet File for \cmd{itf}, and 32 control positions for \cmd{unused}. The last box is a human decision: the code writes the ADES file and submits nothing.\label{fig:pipeline}}
\end{figure}

The package is organised as one module per stage (Table~\ref{tab:stages}, Figure~\ref{fig:pipeline}), with a command-line interface that calls them. Each command reads files and writes one JSON document; the documents of one stage are the input of the next, so a search can be stopped and resumed at any stage, and an output made from the same inputs is not recomputed. All network access goes through one function that spaces requests to each host, limits concurrent requests, retries with exponential backoff under a wall-clock limit (600~s per attempt, 1800~s per request), refuses truncated answers, writes the cache atomically, and logs every request with a contact header; the defaults are one request per second per host and at most two at a time (one for the JPL identification service). No service needs an account. The core depends only on NumPy \citep{harris2020}, SciPy \citep{virtanen2020}, Astropy \citep{astropy2022} and jplephem.

Optional compiled kernels in Rust accelerate the linker, the orbit fit, the sampler, the dense anchor linker and the multi-year growth stage. The kernels repeat the NumPy operations in the same order with the same library calls and no fused multiply-add, so on macOS arm64, where NumPy's element-wise mathematics is the platform library, the outputs with and without them are identical bit for bit (ten benchmark cases compared with stored golden files, Section~\ref{sec:perf}); on Linux x86 with NumPy 2.5.5 they are identical as well on the same ten cases (2026 November 26), although in one of the survey's runs the fitted states from the two paths differed by up to $3.2\times10^{-8}$ (relative) with the same links and rows, and where NumPy uses other vectorised mathematics they are expected to agree to a few units in the last place. The growth kernel of the multi-year mode takes its transcendental functions from a pure-Rust mathematics library and gives the same bits on Linux, macOS and Windows. The survey's own frozen build, which used the C library of each machine, did not: on one test block, machines with and without AVX-512 returned the same candidate rows and nights but differed in the last digits of the fitted parameters and by one or two in internal counters, so a split of a frozen run across machines must first pass an identity block (Section~\ref{sec:identity}).

\begin{deluxetable*}{lll}
\tabletypesize{\scriptsize}
\tablecaption{Stages, commands and modules\label{tab:stages}}
\tablehead{\colhead{Stage} & \colhead{Command} & \colhead{What it does}}
\startdata
Catalogue input & \cmd{fetch} & \parbox[t]{0.55\textwidth}{\raggedright single-night \nscdr\ objects with Gaia/Legacy Survey crossmatch; exposure table} \\
Single-season linking & \cmd{link} & \parbox[t]{0.55\textwidth}{\raggedright multi-night links under a bound-orbit model, presets by distance (Section~\ref{sec:link})} \\
Multi-year linking & \cmd{seeds}, \cmd{grow} & \parbox[t]{0.55\textwidth}{\raggedright seed tables over 1-deg tiles and 2-deg boxes; growth over every year under a frozen rule (Section~\ref{sec:multiyear})} \\
Vetting & \cmd{vet} & \parbox[t]{0.55\textwidth}{\raggedright missing nights, cosmic rays, trails, intra-night, static sources, Kepler fit (Section~\ref{sec:vet})} \\
Orbit & \cmd{fit} & \parbox[t]{0.55\textwidth}{\raggedright barycentric two-body fit, covariance, uncertainty samples (Section~\ref{sec:orbit})} \\
Catalogue precovery & \cmd{precover}, \cmd{lov} & \parbox[t]{0.55\textwidth}{\raggedright other-night detections inside the orbit cloud or along the line of variations (Section~\ref{sec:precover})} \\
Seeded recovery & \cmd{recover} & \parbox[t]{0.55\textwidth}{\raggedright a designated object's published rows as the seed of the growth stage (Section~\ref{sec:recover})} \\
Forced measurement & \cmd{forced} & \parbox[t]{0.55\textwidth}{\raggedright PSF fits on archival DECam CCDs, Gaia-tied (Section~\ref{sec:forced})} \\
Arc extension & \cmd{extend} & \parbox[t]{0.55\textwidth}{\raggedright stacks along clones in other archives against 96 controls (Section~\ref{sec:extend})} \\
Identity & \cmd{identify}, \cmd{known-check}, \cmd{itf} & \parbox[t]{0.55\textwidth}{\raggedright known objects at every epoch and at their own dates; ITF (Section~\ref{sec:ident})} \\
Confirmation & \cmd{confirm} & \parbox[t]{0.55\textwidth}{\raggedright image test on exposures no row used, rows on their own images, controls and twins; tiered verdict (Section~\ref{sec:confirm})} \\
Unused exposures & \cmd{unused} & \parbox[t]{0.55\textwidth}{\raggedright fixed-centroid photometry on exposures no fit used (Section~\ref{sec:unused})} \\
Dynamics & \cmd{libration}, \cmd{classify} & \parbox[t]{0.55\textwidth}{\raggedright Trojan libration test; dynamical classes (Section~\ref{sec:dyn})} \\
Catalogue from images & \cmd{extract} & \parbox[t]{0.55\textwidth}{\raggedright single-epoch source catalogue from DECam CP images (Section~\ref{sec:extract})} \\
Blind image search & \cmd{blindcheck} & \parbox[t]{0.55\textwidth}{\raggedright moving sources on registered frames of any camera, completeness from injected movers, notes sealed before a prediction is read (Section~\ref{sec:blind})} \\
Report & \cmd{export-ades} & \parbox[t]{0.55\textwidth}{\raggedright ADES file with per-measurement times, stations and catalogues (Section~\ref{sec:outputs})} \\
\enddata
\tablecomments{\cmd{run} chains fetch, link and vet for one tile. Every command takes \cmd{--json}, \cmd{--dry-run} and \cmd{--force}; Section~\ref{sec:agents}.}
\end{deluxetable*}

\subsection{What leaves the machine}\label{sec:privacy}
\begin{figure}[tb]
\centering\includegraphics[width=\textwidth]{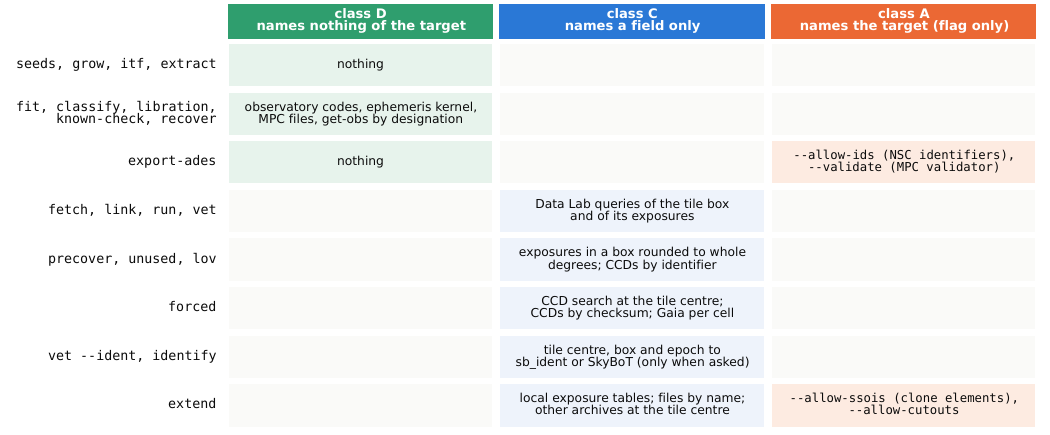}
\caption{Outbound requests of each command by default, by what they reveal about the target. Class~D sends nothing about the target (bulk files, kernels, or a designated object's designation); class~C names only a field (a $1^\circ$ tile cell, an exposure or file identifier, a CCD centre); class~A names the target and is sent only with the flag written in its cell, without which the command stops with exit code~2. \cmd{vet --ident} and \cmd{identify} send a tile centre, box and epoch, and only when that option or command is used. From the per-command table of the documentation at commit 3634a2a; Astropy's IERS tables are fetched outside this mechanism and carry nothing about the target.\label{fig:privacy}}
\end{figure}

An archival search handles positions of objects that nobody has reported yet, and every query to a public service discloses something. \os\ therefore classifies each outbound request by what it reveals: class~A names the target (its position, orbit or catalogue identifiers), class~C names only a field (a $1^\circ$ tile cell, an exposure or file identifier, a CCD centre), class~D names nothing about the target (bulk files, ephemeris kernels, a designated object's designation). By default no request names a position finer than the tile cell: field stars, CCD searches, the static-source query of \cmd{vet} and known-object look-ups go per cell and are cut locally. The class~A requests run only with an explicit flag of the run (Figure~\ref{fig:privacy}); without one they raise an error with exit code~2. A strict mode sends only requests on an allowlist. The offline test suite checks the class of every command's requests; a recount of the requests of a real run against this design has not yet been made.

\section{Catalogue input}\label{sec:input}

For a sky tile (a $1^\circ\times1^\circ$ cell queried with a $0\fdg15$ margin, so neighbouring tiles overlap by $0\fdg3$), the code queries the Astro Data Lab \citep{fitzpatrick2014,nikutta2020} for the \nscdr\ objects whose measurements all fall within one night ($\Delta\mathrm{MJD}<0.6$~d), with flags for a Gaia DR3 \citep{gaia2016,gaia2023} or Legacy Surveys DR10 \citep{dey2019} counterpart within $1\farcs5$, and for the DECam exposures within $1\fdg6$ (time, centre, filter, exposure time, 95\% completeness depth and seeing). Objects with a counterpart are static and are dropped; the others are cut on shape (FWHM $0\farcs7$--$3''$) and SExtractor flags ($<4$). \nscdr\ also holds the public exposures of Mosaic-3 (Mayall) and 90Prime (Bok), whose single-night objects the object table does not tell apart from DECam ones; each row is given the MPC station of the exposure that contains it in time and on the sky (695 for Mosaic-3, V00 for 90Prime, W84 otherwise), from a table of the 71{,}164 \nscdr\ exposures of the two cameras shipped with the package, and the linker and the fits use that station. North of Dec~$+30^\circ$ a third or more of the single-night rows come from Kitt Peak, whose parallax differs from that of Cerro Tololo by about $0\farcs2$ at 40~au; for the designated Centaur 2014~YX$_{49}$, a link fitted with every row at W84 has an rms of $0\farcs127$, and $0\farcs055$ with the right stations. The dense mode keeps only DECam rows. Magnitudes in each band are converted to $V$ for a solar-coloured object \citep{willmer2018}, so that detections in different filters can be compared. A detection table from another catalogue can replace \nscdr\ through a source plugin (Section~\ref{sec:agents}), and Section~\ref{sec:extract} builds such a table from images.

\subsection{Detections the catalogue does not contain}\label{sec:code7}
\begin{figure}[tb]
\centering\includegraphics[width=\textwidth]{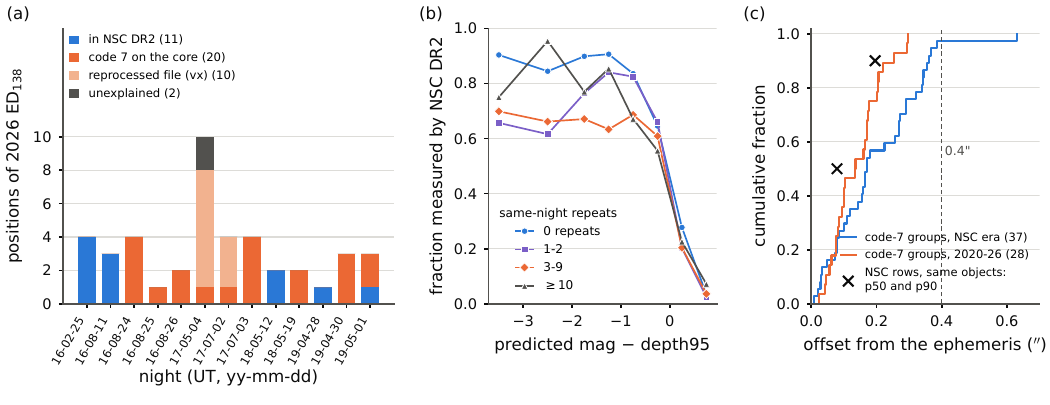}
\caption{Detections lost to the Community Pipeline's transient mask (data-quality code~7) and what the mask gives back. (a) The 43 published positions of the designated TNO 2026~ED$_{138}$ on \nscdr-era DECam images, by night and by why \nscdr\ has or lacks a measurement there: 11 are in the catalogue; at 20, code~7 covers 40--49 of the 49 pixels around the object; 10 lie on files that exist today only in a reprocessed version that does not write the code, so code~7 is the likely but unverifiable cause; at 2 the mask is clean and the loss is unexplained. (b) Fraction of known-object positions with an \nscdr\ measurement, by predicted magnitude minus the exposure's 95\% completeness depth and by the number of other same-night, same-band exposures that hold the object (19{,}524 object--exposure pairs of designated objects with secure orbits). (c) Offsets from the ephemeris of the code-7 pixel groups found at 65 known-object detections hidden by code~7 (37 in the \nscdr\ era, 28 in 2020--2026), against the median and 90th percentile of the \nscdr\ rows of the same objects (crosses); the dashed line is the $0\farcs4$ linking tolerance suggested for such rows.\label{fig:code7}}
\end{figure}

The catalogue stage cannot recover a detection that the catalogue never made, and one cause of such losses is systematic. The DECam Community Pipeline \citep{valdes2014} marks with data-quality code~7 the pixels that its own exposure differencing finds transient, and a moving object in a repeated sequence is such a transient; \nscdr\ masks every non-zero code. The designated TNO 2026~ED$_{138}$ has 43 published positions on \nscdr-era DECam images, of which \nscdr\ holds 11. Of the 32 it lacks, code~7 covers the PSF core at 20 (and at none of the 11 it holds, against 0--0.5\% of comparably bright sources on the same CCDs); 10 lie on files since reprocessed without the code and 2 are unexplained. With code~7 treated as a good pixel, a 5$\sigma$ extraction detects the object within $0\farcs2$ at all 20 (Figure~\ref{fig:code7}a). The loss is not peculiar to this object: over the known objects of the survey's truth set, the fraction of positions at least 1~mag brighter than the exposure's depth that \nscdr\ measured falls from 84--91\% on exposures with no same-band repeat on the night to 63--70\% with 3--9 repeats (Figure~\ref{fig:code7}b).

The mask itself can restore such rows without the images. In a pilot on 121 exposures, every one of 65 known-object detections hidden by code~7 had a group of code-7 pixels at its predicted position (65/65 within $1''$, 64/65 within $0\farcs5$), against 0.1\% of 1040 shifted positions within $1''$. A filter on group area (10--300~px), isolation from other codes and elongation ($a/b\leq3$) keeps all 65 and removes most cosmic-ray halos, leaving about 100 (2015) to 230 (2016) rows per deg$^2$ per exposure\est, against about 285 \nscdr\ single-night objects. The centroids are worse than catalogue astrometry: offsets from the ephemerides have median $0\farcs17$ and 90th percentile $0\farcs36$ in the \nscdr\ era, against $0\farcs08$ and $0\farcs20$ for \nscdr\ rows of the same objects. Such rows can therefore drive linking with a looser tolerance (about $0\farcs4$\est) but must be re-measured on their CCD before they enter an orbit quoted at the $0\farcs12$ level. Of the bright detections that the catalogue misses, code~7 covers about 54\%; how many objects this adds survey-wide is not measured. The mask-row catalogue is not yet part of the package; \cmd{extract} keeps code~7 by default (Section~\ref{sec:extract}).

\section{Linking}\label{sec:link}

\subsection{Motion model}
In the tangent plane at the field centre, with $\gamma=1/d$ the inverse barycentric distance at the reference time, $(\alpha,\beta)$ the angular position and $(\dot\alpha,\dot\beta)$ the angular velocity of the object, $\dot\gamma$ a small radial term and the Sun's pull approximated by a uniform contraction $c=GM\gamma^3t^2/2$, the observed gnomonic coordinate is \citep{bernstein2000}
\begin{equation}
\theta_x=\frac{\alpha(1-c)+\dot\alpha t-\gamma x_E}{1+\dot\gamma t-c-\gamma z_E},\qquad
\theta_y=\frac{\beta(1-c)+\dot\beta t-\gamma y_E}{1+\dot\gamma t-c-\gamma z_E},
\label{eq:bk}
\end{equation}
where $(x_E,y_E,z_E)$ is the observer's barycentric position in the tangent frame, including the geocentre and the observatory offset from the MPC parallax constants. For fixed $\gamma$, and neglecting the small terms, the quantity $u=\theta+\gamma(E_{xy}-\theta E_z)$ moves on a straight line. The radial term carries a Gaussian prior with width proportional to $\gamma$ times the escape speed.

\subsection{Seeds, triples and extension}
\begin{enumerate}
\item For each node of a grid in $\gamma$ (step $2\times10^{-4}$~au$^{-1}$ across the search range) a $k$-d tree of $u$ is built per night.
\item Seeds are pairs of nights at most \cmd{dtmax} apart (40~d by default) with at least one night between them, and pairs of detections closer than the escape speed allows.
\item For each detection of an intermediate night near the interpolated line, $\gamma$ of the triple is solved in closed form (because $u$ is linear in $\gamma$, the grid sets only the seed tolerance), and the triple is kept if its residual is below $3.5\sigma$.
\item Seed sets with three or more nights are fitted with the six parameters of Equation~(\ref{eq:bk}) under the prior; a point that spoils the fit is dropped and the set refitted.
\item Each set is extended to the remaining nights, nearest in time first: the ten detections nearest the prediction (within $600''$) are tried, and the first that keeps the rms below $2.5\sigma$ joins.
\item Links with at least \cmd{nmin} nights (4 by default) are kept, longest and tightest first, dropping any that shares two detections with a link already kept. A link belongs to the tile whose cell holds its mean position, computed as a mean of unit vectors so that it is correct across RA~$0^\circ/360^\circ$.
\end{enumerate}
Default parameters: 30--150~au, astrometric $\sigma=0\farcs2$, magnitudes within 1~mag.

\subsection{Modes}
Table~\ref{tab:modes} lists the presets. The \emph{near} mode (8--35~au) drops the assumption about the direction of motion and runs two passes with different seed windows; its seed tolerance uses the Earth's actual deviation from a straight line over the seed window instead of a fixed value, and its links must pass an exact two-body fit at the vetting stage. The \emph{dense} mode is the anchor linker that the survey used on crowded tiles: before pairing, each row gets its exposure, exposures with more than 100{,}000 rows are dropped and a clump mask removes over-dense cells of an exposure ($30''$, then $120''$); links grow only from rows confirmed on their night or that no other exposure covered. On the 13 validation tiles it links 9 of 15 known objects with 10 links and none in two rotated controls per tile, in 0.25~s, against 12 of 15 with 914 links (1754 in controls) in 70~s for the default linker; its links stay within one season. \emph{Cross-tile} linking (\cmd{--blocks 3}) merges the single-night objects of the $3\times3$ tiles around a tile and keeps only links centred in the middle tile, because an object near 30~au moves about $1\fdg5$ in 40~days and leaves its tile before collecting four nights; at that density the extension rms limit is tightened to $0\farcs25$. A tile denser than 30{,}000 detections per deg$^2$, a block of more than 200{,}000 detections or, in dense mode, a tile with more than $10^6$ rows after the reductions is not searched and is written as \texttt{not\_searched} (\texttt{tiles\_left\_out} for a block), so that the searched area can be computed from the outputs.

\begin{deluxetable}{lccc}
\tabletypesize{\scriptsize}
\tablecaption{Single-season linking presets\label{tab:modes}}
\tablehead{\colhead{Mode} & \colhead{Distance (au)} & \colhead{Seed window (d)} & \colhead{Vetting extra}}
\startdata
tno (default) & 30--150 & 40 & --- \\
mid & 15--30 & 20 & --- \\
far & 80--1500 & 120 & $\geq5$ nights, bound fit $\leq0\farcs3$ \\
multiyear & 80--150 / 150--300 / 300--3000 & 120 / 250 / 600 & bound fit $\leq0\farcs3$ \\
near & 8--14 / 14--35 & 20 / 40 & $\geq5$ nights, exact fit \\
dense & 25--80 & anchor & evidence counters \\
\enddata
\tablecomments{Near-mode vetting also requires a fit rms $\leq0\farcs2$ ($V\leq22.5$) or $0\farcs25$ (fainter), heliocentric $e\leq1.1$ or a bound fit, and drops clusters of links that share four nights. The \cmd{link --mode multiyear} preset extends single-tile links over every year; the multi-year linker of Section~\ref{sec:multiyear} is a separate stage.}
\end{deluxetable}

\subsection{Multi-year seeds and growth}\label{sec:multiyear}
Objects caught on a few scattered nights per year never collect four nights in 40~days. For them \os\ ports the survey's multi-year linker, which follows the seed-and-grow structure of the DES searches \citep{bernardinelli2022}. \cmd{seeds} loads the tile files (exposure of each row, magnitude error, cuts, exposure cap and clump mask), keys every row uniquely across tile files, and writes seed tables over $1^\circ$ tiles and $2^\circ$ boxes on a lattice with DES-style windows, plus the growth catalogue. \cmd{grow} fits each seed, attaches rows of other nights inside its prediction ellipse night by night with refits, and applies a final rule. The rule used in the survey, frozen before its held-out tests, is shipped as the preset \cmd{a2} (a file whose SHA-256 is checked and which is refused if edited): at least 7 distinct nights, an arc of more than 183~days after cuts, a bound orbit in the 25--80~au box, $\chi^2/\nu\leq4$ during growth and $\leq2$ on the final set, at least three nights more than 150~days from the seed, and a chance probability $P_{\rm chance}=P[\mathrm{Poisson}(f)\geq n-(n_{\rm seed}+3)]\leq0.02$, where $f$ is the kernel's expected number of chance attachments and $n$ the number of nights. Shift controls (\cmd{--control shiftN}) move every night of the catalogue rigidly by 20--$60''$ per axis, so that nothing real links. The Earth comes from the DE440s kernel on a 0.125-day grid. Neither command sends anything.

\begin{figure}[tb]
\centering\includegraphics[width=\textwidth]{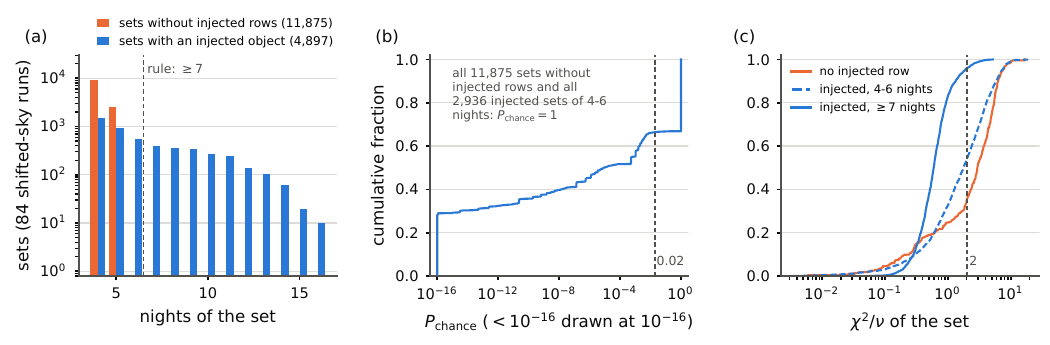}
\caption{What the final rule of the multi-year growth sees, on the shifted sky of the 84 runs of the injection test of Section~\ref{sec:retro} (21 batches of retrograde objects and of their prograde twins on 140 tiles), with no final rule applied. Orange: the 11{,}875 growth sets that hold no injected row, i.e.\ chance combinations of catalogue rows; blue: the 4897 sets that hold an injected object. (a) Nights per set; the rule asks for at least seven. (b) Chance probability of the 1961 injected sets of seven or more nights; every set of fewer than seven nights has $P_{\rm chance}=1$ by construction. (c) $\chi^2/\nu$ of the sets; the final cut is 2 (4 during growth). Synthetic orbits only.\label{fig:chance}}
\end{figure}

\begin{figure}[tb]
\centering\includegraphics[width=\textwidth]{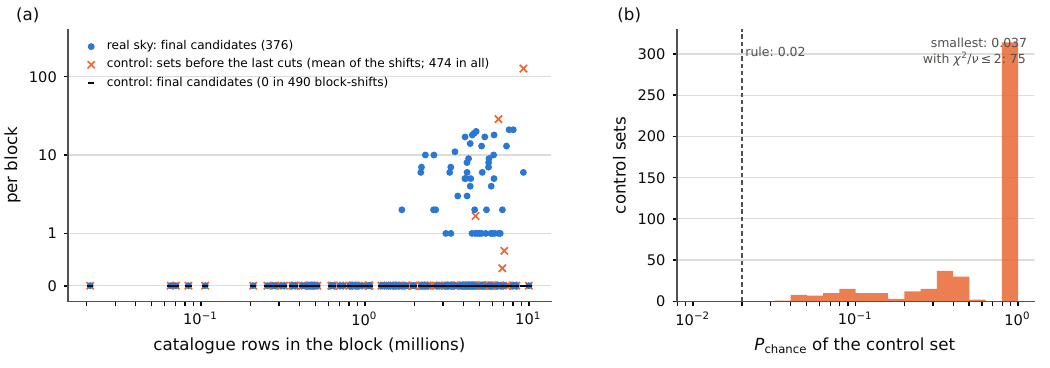}
\caption{Real and shifted-sky counts per block of the survey's multi-year production on \nscdr\ (rule A2; 165 blocks, three control shifts each, of which 490 block-shifts completed; counts only). (a) Against the catalogue rows read by the growth: final candidates on the real sky (376 in all, known objects included), final candidates in the controls (none), and control sets of seven or eight nights before the last cuts on $\chi^2/\nu$, $P_{\rm chance}$ and duplicates (474 in all; mean over the shifts of a block). (b) Chance probability of those 474 control sets: the smallest is 0.037, against the cut at 0.02; 75 of them have $\chi^2/\nu\leq2$. The same controls are summarised in \citet{cerati2026survey}.\label{fig:blocks}}
\end{figure}

The port was checked against the survey's code on a public fixture of 49 tiles that holds only designated objects: the 64 seed tables are the survey's own (same rows in the same order, $\gamma$ to $10^{-10}$), and the growth candidates agree to the last bit (rows, nights, $\chi^2/\nu$, $P_{\rm chance}$); the fixture gives 7 candidates and none in three shift controls. The fixture is a region cut, not a recall measurement. The held-out recall of the rule, its shifted-sky controls over the survey's footprint and its purity as a function of the number of nights are given in \citet{cerati2026survey}; in short, 7-night candidates have no control counterpart, while at six nights real and control counts are indistinguishable, which is why the rule asks for seven. Section~\ref{sec:retro} adds an injection test of the same rule. On the shifted sky of that test (Figure~\ref{fig:chance}), none of the 11{,}875 growth sets made only of catalogue rows has more than five nights; below seven nights the threshold $n-(n_{\rm seed}+3)$ of the chance probability is not positive, so $P_{\rm chance}=1$ by construction and the night floor and the chance cut act together. Of the 1961 sets of seven or more nights that hold an injected object, 1302 pass $P_{\rm chance}\leq0.02$. In the survey's production on \nscdr\ (Figure~\ref{fig:blocks}), 490 shifted-sky block runs gave no final candidate, and none of their 474 sets of seven or eight nights reached $P_{\rm chance}\leq0.02$ before the last cuts (smallest 0.037).

\section{Vetting}\label{sec:vet}

Multi-night links of four nights drawn from a large catalogue are mostly chance alignments of noise, cosmic rays, pieces of satellite trails and variable sources. The vetoes of Table~\ref{tab:vetoes} are applied in order; a link is rejected by the missing-night, intra-night, static or Kepler veto, or if fewer than four nights remain after dropping trail detections and, when at least two detections are flagged as cosmic rays, those too. The last veto exists because Equation~(\ref{eq:bk}) is approximate: a bound barycentric two-body orbit, started at the link distance, must fit all detections within $0\farcs2$ rms, which removes the links that only the simplified model, or only a hyperbolic orbit, can fit.

\begin{deluxetable*}{lll}
\tabletypesize{\scriptsize}
\tablecaption{Vetoes\label{tab:vetoes}}
\tablehead{\colhead{Veto} & \colhead{Rule} & \colhead{Default}}
\startdata
missing nights & \parbox[t]{0.62\textwidth}{on nights in the link span ($\pm5$~d) with an exposure reaching $V+0.3$ where the prediction is good to $5''$, a single-night object must lie within $3\sigma+2''$ on at least this fraction of them (or all but one)} & 0.7 \\
cosmic ray & \parbox[t]{0.62\textwidth}{detection FWHM below $r$ times the exposure FWHM, $r$ by depth margin (0.468 below 0~mag, 0.651 for 0--0.5~mag, else 0.8); dropped only if at least two detections of the link are flagged} & 0.8, 2 \\
trail & \parbox[t]{0.62\textwidth}{at least this many other single-night objects of the same exposure within $5'$ on a line through the detection (distance $<1\farcs5$)} & 5 \\
intra-night & \parbox[t]{0.62\textwidth}{where another deep exposure of the same night covers a detection, it must be confirmed there; vetoed if none is and there are $\geq2$ such nights (or one and rms $\geq0\farcs15$)} & --- \\
static & \parbox[t]{0.62\textwidth}{another \nscdr\ object within this radius seen on a different night; vetoed if two or more detections have one} & $1''$ \\
Kepler & \parbox[t]{0.62\textwidth}{best bound barycentric two-body orbit must fit within this rms} & $0\farcs2$ \\
\enddata
\tablecomments{All thresholds are named configuration keys. The cosmic-ray thresholds are the first percentiles of the ratio of detection FWHM to exposure FWHM for the 11{,}877 \nscdr\ detections of known TNOs (of 12{,}762; the others have no FWHM) in the tiles of seven link runs of the survey, by depth margin: 1109 detections fainter than the depth, 4301 within 0.5~mag of it; brighter bins keep 0.8.}
\end{deluxetable*}

Two of these rules were calibrated on known objects, and the calibration is part of the method. In the survey, the 70\% threshold of the missing-night veto removed 11 of 37 known objects with links of five or more nights, and the depth-dependent cosmic-ray veto lost 32 of 1331 known-object links, against 146 for a flat cut at 0.8 times the exposure FWHM (version 1 of the survey, \citealt{cerati2026v1}). Because the same survey's known objects also enter the recall benchmark (157 of the 205 known-object detections of the validation tiles are in the cosmic-ray calibration sample), the benchmark is not independent of these thresholds. A split of the calibration sample by object measures how far the thresholds carry over: set from the detections of one half of the objects and applied to the other half, they flag 0.7\% of its detections and lose 17 of its 634 known-object links (15 of 697 the other way round), the same losses as the thresholds set from all the data, against 71 and 75 for the flat cut. This tests the procedure on objects it did not see, but within the same survey and catalogue.

\section{Orbits and uncertainties}\label{sec:orbit}

Orbits are two-body orbits about the Solar System barycentre with $GM$ equal to that of the Sun plus the planets, propagated in universal variables (any eccentricity), with light-time iteration, UTC at the interface and TDB inside, and the observer from Astropy's built-in Earth ephemeris plus the MPC parallax constants of any station. A barycentric rather than heliocentric two-body orbit is used because the Sun's reflex motion would otherwise leave errors of tens of arcseconds over a few years for a TNO. The fit is parametrised by sky offsets from a reference observation, barycentric distance and velocity: a grid over distance (2\% steps, 15--200~au by default) and radial velocity keeps the bound nodes, and the best node is polished by a free six-parameter Levenberg--Marquardt fit. The covariance is $(J^{\rm T}J)^{-1}$ scaled by $\chi^2/\nu$ when that exceeds one. On request (\cmd{fit --unbound}) the grid admits radial velocities up to twice the local circular speed and keeps unbound nodes, so the fit and the samples can be parabolic or hyperbolic, and its smallest distance can be lowered to about 1~au (\cmd{--r-min}; distances that the line of sight of the reference observation cannot reach are skipped). Inside about 10~au the barycentric two-body model ignores the planets, which is acceptable over weeks; longer arcs need Find\_Orb. On synthetic arcs, a hyperbolic orbit at 4~au ($e=1.996$, 40~days) and a parabolic one at 25~au over two seasons are fitted with rms $0\farcs025$ and $0\farcs033$ and $e$ within 0.001, where the bound fit leaves $7''$--$47''$ or finds no orbit. The linkers, the Kepler test of \cmd{vet}, \cmd{lov} and the multi-year growth stay bound on purpose. A link's distance is only the start of the vetting fit, which refits the distance and radial velocity freely ($\pm30\%$ grid, then the six-parameter fit): in a test, a link whose distance is 20\% wrong passes the Kepler test at $0\farcs062$, while an orbit held at that distance misses by $41\farcs6$.

Uncertainty samples are linear Gaussian draws from the covariance for arcs longer than 300~days. For shorter arcs, where the covariance is not a useful description, the code uses statistical ranging: a distance--radial-velocity grid aligned with the axes of the linear error ellipse, shrunk three times to the region $\Delta\chi^2<16$, node weights $\exp(-\Delta\chi^2/2s)$ and a Gaussian draw of the other four parameters at each node; unbound samples are dropped. Searches that extrapolate an arc of a few nights by years can use the union of the two clouds: from the 27-day arc of 2015~BH$_{518}$ the ranging cloud alone misses its 2019 positions by $13''$, while the union of 20{,}000 clones holds a clone within $0\farcs6$ of all ten checked positions of 2015--2019. Elements are osculating ecliptic J2000, barycentric and heliocentric. Every state carries its frame and centre explicitly, and conversion functions change both.

For published orbits, three steps can be delegated to external codes that \os\ only calls: Find\_Orb \citep{findorb} for the fit (with the JPL DE440 ephemeris, \citealt{park2021}, required), REBOUND \citep{rein2012,rein2015} for integrations, and photutils \citep{photutils} for forced measurements. On the Neptune Trojan 2005~TN$_{53}$ (23 MPC observations, 2005--2007), Find\_Orb (build of 2026 October 21, JPL DE440; 21 observations used, 2 rejected) and the internal fit differ by 0.11--0.74$\sigma$ in the six elements (rms $0\farcs225$ against $0\farcs221$). REBOUND and the internal integrator give the same class (L4), libration centre and amplitude to $0\fdg001$ for three clones over 10 and over 100~kyr (centre $59\fdg1$, amplitude $9\fdg5$ at 100~kyr). photutils agrees with the internal measurement to $0\farcs0001$--$0\farcs0003$ in position and within 0.3--2.9\% in flux on three synthetic CCDs with an injected mover of S/N~$\approx25$, and to $0\farcs0001$ and 0.5\% on a public DECam CCD of 2014~QX$_{441}$; an earlier comparison on 40 archival CCDs, made when the backend was added and not repeated here, gave $\leq0\farcs015$ (median $0\farcs0002$) and 0.90--1.06 in flux. These figures come from \texttt{tests/test\_external.py} and \texttt{tests/test\_photutils.py} (all seven tests pass, the network test included) and from a script that prints the values those tests bound, run on 2026 November 26 at commit fbe6847 on Linux x86 (Python 3.12.3, REBOUND and photutils from PyPI).

\section{Precovery in the catalogue}\label{sec:precover}

\cmd{precover} finds the exposures that the orbit cloud crosses over the \nscdr\ era and weights each by $P_{\rm in}\,P_{\rm det}$, where $P_{\rm in}$ is the fraction of samples inside the $1^\circ$ field and
\begin{equation}
P_{\rm det}=\frac{0.9}{1+\exp[(m-m_{95})/0.2]}
\end{equation}
for the expected magnitude $m$ in that filter and the exposure's 95\% completeness depth $m_{95}$ (the factor 0.9 stands for chip gaps and masks). The exposure query names the track box rounded out to whole degrees. Exposures with $P_{\rm in}P_{\rm det}>0.02$ outside the arc's own nights are searched, downloading the catalogue tiles with the largest expected yield first. A single-night object is a candidate if it lies within $5''$ of a sample, or within twice the local sample spacing plus $2''$, and within 1~mag of the expected magnitude; each candidate is refitted with the arc (kept if bound with rms $<0\farcs2$) and grown greedily with companions on other searched exposures (within $4''$ of the refitted prediction). The result is a list of catalogue nights consistent with the orbit; it is not a confirmation. In the survey, catalogue precovery of shifted links led to false confirmations in 2.2\% of trials when the proposed nights were verified only by image checks \citep{cerati2026survey}.

\cmd{lov} searches along the line of variations of a short arc instead: every catalogue detection within the line's width at its epoch and the magnitude window is taken in one vectorised pass, groups are refitted and grown, and four controls rotated by $\pm3^\circ$ and $\pm6^\circ$ about the ecliptic pole give the chance level of a pre-registered hit rule. On arcs of 2--4 days from deeper imaging, its strong-hit rate equalled that of its controls (Section~\ref{sec:hsc}), so for such arcs it has no measurable power.

\subsection{Seeded recovery of designated objects}\label{sec:recover}
\cmd{recover} takes the published astrometry of a designated object with a short or old arc (MPC get-obs by the designation alone, or a local file), weights each row by era (0\farcs45 before 2005, 0\farcs35 in 2005--2009, 0\farcs20 after), moves it to the kernel's topocentre, and adds it to the growth catalogue as rows no other seed can take. The growth kernel then searches the corridor that the seed allows over every year of the catalogue (20--100~au). The frozen rule \cmd{lostrec} accepts a set with at least four catalogue nights, $d_\chi\leq3$ (the increase of $\chi^2$ over the seed's fit per added degree of freedom) and $P^*\leq0.05$, where $P^*$ includes the number of sets the seed produced; three nights are only a hint, and two disjoint passing sets make the result ambiguous. Shift controls run as for \cmd{grow}. The held-out test of the rule (truncated arcs of designated objects) and its controls are reported in \citet{cerati2026survey}. The port gives the survey's sets to the last bit on the survey's self-check and on a catalogue of the \nscdr\ rows within $0\fdg3$ of the track of 2016~SS$_{57}$, controls included; on that object the package's own fit reduces $\sigma_a$ from 0.107 to 0.0029~au. $P^*$ depends on the catalogue's extent: moving only the origin of the 0.05-deg counting grid changes $f$ by a factor of two (on 2016~SS$_{57}$, $P^*$ between $1.2\times10^{-6}$ and $6.5\times10^{-6}$), harmless there but not near the cut. The rule was tuned on \nscdr\ rows only; with seeds of a few days and 2020--2026 DECam rows, the survey saw one false four-night control recovery in 147 passes.

\section{Forced measurement on DECam images}\label{sec:forced}

\cmd{forced} finds the public DECam Community Pipeline \citep{valdes2014} CCDs that contain the best prediction on dates when the 95\% extent of the cloud is small, downloads one CCD per exposure, and evaluates the pipeline's TPV distortion polynomial directly. Gaia DR3 stars on the same CCD ($17<G<20.3$, unsaturated, propagated with proper motion) give the median WCS offset, the PSF width and the aperture correction. The target is measured by forced PSF photometry at the prediction and then by a free Gaussian fit started at the matched-filter peak inside the $3\sigma$ ellipse of the prediction covariance plus the PSF. The suggested acceptance is S/N~$\geq5$, inside the ellipse, at least three calibration stars, no source at the same sky position on two or more CCDs of other nights, and a PSF-width ratio of 0.5--1.6 at S/N~4--6 and 0.7--1.5 above. The width window was calibrated in the survey on 115 detections, 100 of which were of candidates, so it assumes those candidates are real \citep{cerati2026v1}. The CCD list of an exposure is cached per exposure and position set, and a CCD whose calibration query failed is reported as failed, not as unmeasurable.

\begin{figure}[tb]
\centering\includegraphics[width=\textwidth]{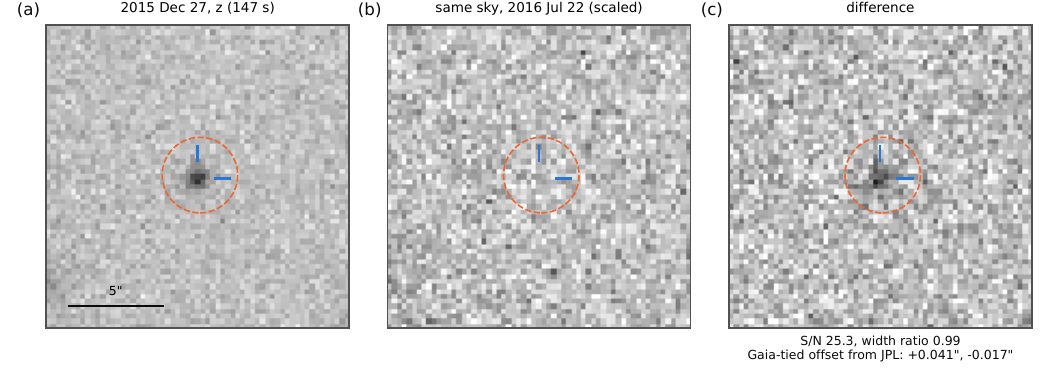}
\caption{Forced measurement of the designated TNO 2014~QX$_{441}$ on the DECam $z$ exposure of 2015 December 27 used in the forced-measurement validation. (a) The exposure around the JPL Horizons prediction (dashed circle, radius $2''$); the ticks mark the fitted position. (b) The same sky on an exposure of 2016 July 22, resampled through the two pipeline WCS and scaled to the first. (c) Their difference: the object remains and the static sky goes; \cmd{forced} itself does not difference, but it uses frames of other nights in the same way for its static test. The fit gives S/N~25.3 and a PSF-width ratio of 0.99, and the Gaia-tied position lies $0\farcs041$ and $-0\farcs017$ from JPL.\label{fig:forced}}
\end{figure}

The input detections of the link are measured too. They validate the astrometry, and if two or more of them, measured at S/N~$\geq4$ within $1''$, are not point sources, the link is rejected as made of artefacts: several links with excellent orbit fits were made of cosmic rays in the survey. Where Pan-STARRS1 DR2 \citep{chambers2016,flewelling2020} covers the field, field stars measured like the target tie the zero point to the PS1 scale transformed to DECam with the \texttt{legacypipe} colour terms, for colours on one scale. Astrometric uncertainties in the ADES output are $\max(0\farcs10,\sqrt{\sigma_{\rm fit}^2+0\farcs05^2})$. Figure~\ref{fig:forced} shows one measurement of the validation (Section~\ref{sec:astrometry}).

\section{Arc extension in other archives}\label{sec:extend}

A link of a few weeks constrains distance and inclination but not $a$ and $e$, and its prediction cloud a few years away can be degrees long. \cmd{extend} grows such an arc iteratively:
\begin{enumerate}
\item draw orbit clones (ranging for arcs under 300~days);
\item select the exposures that may hold the object: from local exposure tables (\cmd{--exposures}), which sends nothing about the target, or, with \cmd{--allow-ssois}, by sending the heliocentric elements of some clones, never the observations, to the CADC SSOIS orbit search \citep{gwyn2012}, which lists exposures of CFHT MegaCam \citep{boulade2003}, DECam, VST/OmegaCAM \citep{kuijken2011}, Pan-STARRS1, Subaru \citep{miyazaki2018} and other instruments;
\item cut the CCDs where the clones fall, on dates when the cloud is short enough, from the archives with anonymous access (CADC, the NOIRLab Astro Data Archive, ESO, MAST, SDSS \citep{york2000} and the ING archive), calibrating raw frames where needed; archives that require an account (SMOKA, \citealt{baba2002}) are prepared as requests for the user to send, and their raw frames, once retrieved, are reduced locally (overscan, bias, flat and a Gaia DR3 TAN-SIP solution per CCD);
\item measure the PSF-matched-filter flux at every clone position on every exposure (Gaia-tied WCS; a Legacy Survey DR10 source masks a position only if it is bright enough to hold the measured flux), combine per clone with inverse-variance weights, and do the same for 96 control tracks, the whole cloud shifted by 60--$180''$;
\item accept the best clone only if it exceeds $\max(P_{95},1.5\,P_{90})$ of the 96 control maxima and every counted control; a control at or above the best clone is first measured like a point and dropped, with the reason recorded, only if it fails the point tests, so that a control on a star or a galaxy cannot veto the object and a real control excess cannot pass;
\item on that track fit a PSF on each exposure and keep a point at S/N~$\geq5$ with a PSF-width ratio in the window of Section~\ref{sec:forced}, a magnitude within 1~mag of the others and no source at the same sky position on frames of other nights;
\item refit; the smaller cloud reaches more dates in the next iteration.
\end{enumerate}
The loop stops when an iteration adds no new night. A second forced pass at the final orbit must find every point again; by construction this pass re-measures pixels close to an orbit fitted to them, so it is a consistency check, not an independent test. The independent test is leave-one-night-out: every new night is re-measured at an orbit fitted without it, against the same 96 controls, and passes if S/N~$\geq5$ and above the control threshold; masked positions are reported as undecided. This runs by default.

The verdict is \texttt{consistent} when at least two new nights pass a static test that could actually be run (a frame of another night covers the position), the joint fit is bound with rms $\leq0\farcs12$, the magnitudes agree (median offset $\leq0.5$~mag), and the second pass and the leave-one-night-out test pass. Identity with known objects is left to the user (Section~\ref{sec:ident}). The verdict is deliberately not called a confirmation: its false-positive rate on control arcs has not been measured with this code (Section~\ref{sec:planned}).

\section{Identity checks and the unused-exposure test}\label{sec:ident}

An archival search can no longer assume that an object it finds is unknown. \cmd{vet --ident} asks the JPL Small-Body Identification service for every survivor, with a second, numerically integrated pass beyond 5.5~au; SkyBoT \citep{berthier2006} is an alternative backend. Because the orbits of recently designated objects can be degrees off a decade from their arc, \cmd{identify} adds two checks. The \emph{inverse screen} places every TNO and Centaur of the JPL SBDB where its own elements put it at its own epoch and compares it with the candidate's nominal orbit and clones propagated to that epoch, so that no long extrapolation of the short-arc orbit enters. The \emph{forward check} propagates the candidate to a recent date and lists known objects inside the clones' 99\% extent plus $70''$. In the survey, the forward check caught three short-arc discoveries that the backward check had missed, and the inverse screen found three further identities \citep{cerati2026v1}.

\cmd{known-check} goes one step further and sends nothing about the candidate. It compares the candidate's orbit and clones with every orbit of the MPC's list of distant objects (or with every MPCORB object with $a>5.5$~au) at those objects' own first, middle and last observed dates, then fits the published rows of each nearby object (MPC get-obs, by designation) jointly with the candidate's rows. Screening the 9371 orbits of the distant-object list takes 0.1~s. Its test case, 2018~GT$_{15}$, lies 16--$34'$ from the candidate's rows by its own MPC orbit, where a cone search at the candidate's epochs misses it; over the survey, identification by orbit found 14 designated objects that a position check had missed \citep{cerati2026survey}. \cmd{itf} searches the MPC Isolated Tracklet File for one-night tracklets of other stations inside the clone cloud that move like the nearest clone and fit jointly with the arc; two shifted copies of the file give a chance level. An ITF hit is a night to verify, never a confirmation.

\label{sec:unused}
Positions enter a fit only while it stays consistent, so small residuals are conditioned on that selection. \cmd{unused} measures fixed-centroid forced S/N at the predicted position on every NSC-era DECam exposure that covers the prediction, is at least 0.3~mag deeper than the expected magnitude, has a 95\% prediction extent $\leq3''$, and contributes no position, and the same at 32 control positions shifted by 60--$120''$. The CCDs are found by exposure name alone, so no position is sent. With $N$ eligible exposures, $f_{\rm det}$ the fraction with S/N~$\geq3$ and a depth-weighted stack S/N, an object passes if $N\geq3$, $f_{\rm det}\geq0.5$ and stack~$\geq5$, fails if $N\geq3$, $f_{\rm det}\leq0.2$ and stack~$<3$, and is otherwise inconclusive. These rules were fixed post hoc in the survey on 30 designated TNOs and their controls (30/30 truth objects and 12 of 1663 control tracks pass; \citealt{cerati2026v1}). The identifier-only image path reproduces the survey's guard on one exposure of 2015~DW$_{249}$ (S/N 12.906, the guard's value to $4\times10^{-8}$; controls 2/24 in both); a live reproduction of the 30-object truth sample with the packaged code is still pending (Section~\ref{sec:planned}).

\section{Confirming a candidate}\label{sec:confirm}

A link that survives vetting and fits well is still a set of catalogue rows chosen because they fit. \cmd{confirm} asks a different question: does the sky show the object where its orbit says it should be, on exposures that played no part in finding it? The command takes the rows of a track and returns one of a fixed set of verdicts, decided by thresholds frozen before the command was written. They were taken from the pre-registered rules of the survey that used it and are stored with a SHA-256 hash that every report prints.

\paragraph{Plan.} An orbit and 400 clones are fitted to the rows alone (ranging for arcs under 300~days). Local exposure tables (DECam from the NOIRLab archive, CFHT MegaCam and Subaru HSC) decide which exposures hold the object, so nothing about the target is sent to a service: CCDs are requested by exposure name. An exposure is eligible when it is more than 0.45~d from every row, the 95\% extent of the clone cloud on it is at most $1''$, and the predicted S/N is at least 3. At most two exposures per night and twelve in total are taken, in turn from each opposition. A track with fewer than two eligible nights is not testable.

\begin{figure}[tb]
\centering\includegraphics[width=\textwidth]{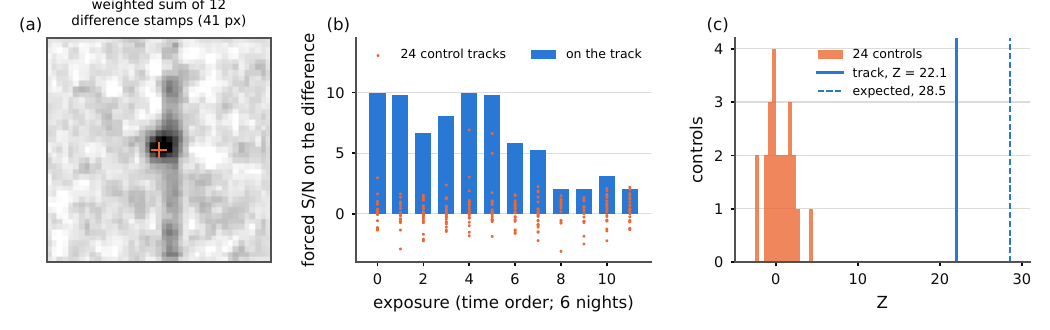}
\caption{The sum along the track on difference images for the designated TNO 2026~BV$_{14}$, on 12 DECam exposures of 6 nights that no row of its link used (survey code, 2026 November 27). (a) Weighted sum of the 12 difference stamps centred on the prediction (cross). (b) Forced S/N at the prediction on each difference (bars) and at 24 control tracks displaced by 60--$120''$ (dots). (c) The statistic $Z=\sum w x/\sqrt{\sum w^2}$ of the track (22.1) against those of the controls (largest 4.5) and the value expected at the predicted magnitude (28.5).\label{fig:trackstack}}
\end{figure}

\paragraph{Stack test.} On each exposure the command measures forced PSF photometry at the predicted position, at eight local tracks $\pm4''$ and $\pm8''$ along and across the motion, and at 24 null tracks placed away from it. Exposures whose flux is a clear outlier against the rest are clipped. The stamps are then stacked along the motion. The stack passes when it covers at least two nights, its total S/N is at least 5, every jackknife subset (one night left out) keeps S/N~$\geq4$, the stacked centroid lies within $1''$ of the prediction, the target exceeds each local track, and at most one null track meets the flux part of the rule. The same measurement is made for four twins, copies of the track displaced by 20--$50''$ with a fixed seed. A twin passes only by chance, so the twins and null tracks measure the false-positive rate of every run, and the report prints it beside the verdict. The survey also applied the same idea on difference images, with each exposure minus two templates of other nights and the sum weighted by the predicted S/N (Figure~\ref{fig:trackstack}); on 12 links of designated objects it passed all 8 that had exposures on two or more nights, and 1 of 11 testable links shifted off their objects.

\paragraph{Rows on their own images.} Every input row is measured on its own exposure. It must be a point source with S/N~$\geq5$ and a width ratio of 0.6--1.6 within $1''$ of the catalogue position, and it must not appear at the same sky position on two exposures of other epochs (the static check). For a new row from the stack exposures, at most 2 of 24 control places on the same CCD may pass the same test. Three further tests act on the rows that pass: a row narrower than the stars on the same CCD (width ratio below 0.8 and a concentration above theirs by more than 0.10) is treated as an artefact; on a night with two or more rows, the displacement between them must match the one predicted by an orbit fitted to the other nights ($\chi\leq3$, tested only where the predicted motion exceeds $3\sigma$); and a row more than 1.0~mag from the other rows in its band, or 1.5~mag from all rows after nominal colour terms, is removed. All three come from failures seen in the survey: links made partly of cosmic rays that still fitted an orbit, two unrelated sources paired on one night, and rows whose brightness disagreed with the rest of the link.

\paragraph{Fit, identity and tiers.} The rows that pass are fitted jointly with the internal fitter or Find\_Orb \citep{findorb}. Rows the fitter rejects are removed once and never in a loop. With three or more oppositions, each opposition must be predicted within $2''$ by the others (leave-one-opposition-out). The known-object check of Section~\ref{sec:ident} and a duplicate check against the user's own registry run on the final rows. The tiers are evaluated in order. \texttt{full\_bar} requires input rows on their images in at least two oppositions, at least one confirmed night the fit never used, a bound joint fit with rms~$\leq0\farcs12$ and $\sigma_a<0.1\,a$, the leave-one-opposition-out test (or two unused nights with only two oppositions), no static positive, an empty identity and registry check, and no failed download. \texttt{stack\_confirmed} means that the stack test passes. \texttt{probable} means that the images agree with the rows but no independent night exists yet. A known object is reported as \texttt{known:<designation>} together with the tier it reached, so the known objects of a field measure the efficiency of the test.

\section{Dynamics}\label{sec:dyn}

\cmd{libration} integrates orbit clones with the Sun (carrying the inner planets' mass) and the four giant planets from DE440s for 100~kyr (DOP853, relative tolerance $10^{-10}$, or REBOUND WHFast) and classifies each clone by the mean longitude relative to Neptune: L4 if it stays in 20--$120^\circ$, L5 in 240--$340^\circ$, escaped if $|a-a_{\rm N}|>1.5$~au, other otherwise. \cmd{classify} integrates the nominal orbit and 50 covariance clones for 10~Myr with REBOUND's MERCURIUS \citep{rein2019}, switching to IAS15 \citep{reinspiegel2015} within three Hill radii, and applies the nomenclature of \citet{gladman2008} as used by OSSOS and DES \citep{bannister2018,khain2020}: resonant if, for a Neptune resonance $p{:}q$ ($q\leq5$, $p/q\leq12$, and 1:1) within 2\% of the mean $a$, the resonant angle librates in at least half of the 1-Myr windows and never circulates; then Centaur, scattering, detached and the classical sub-classes. The class of an object is the majority of its clones and is called secure above 80\% agreement; arcs under 300~days or with $\sigma_a/a>5\%$ are not classified. The criteria of \citet{bernardinelli2022} are available as an alternative vote.

\section{Single-epoch catalogues from images}\label{sec:extract}

For DECam data that \nscdr\ does not cover (after 2019, or programmes it left out), \cmd{extract} builds a source catalogue from a Community Pipeline image and its data-quality mask: background and noise on a 128-pixel mesh interpolated between the true block centres, $5\sigma$ peaks of the image smoothed with a 1.6-pixel Gaussian that are local maxima and away from masked pixels and edges, first-moment positions through the pipeline WCS, aperture fluxes on the pipeline zero point and second-moment widths. Pixels flagged with code~7 are kept and their sources tagged by default (\cmd{--mask-dq7} masks them), because masking them loses moving objects on exposures taken in dense sequences (Section~\ref{sec:code7}): in the survey's 2020--2026 extraction, none of 407 known-mover detections at 0--3 same-night same-band repeats was flagged, against 132 of 183 at ten or more. An earlier version expanded the mesh with the first and last blocks on the image edges instead of the block centres, reading the sky up to 189~px away; after the fix, on two CCDs of a DECam $g$ exposure, 85 of 1926 rows were lost and 64 gained, and matched rows moved by a median 0.0008~px. The output is identical to the survey's corrected extractor. Linking these catalogues needs single-night objects built from many exposures, which this version does not yet do.

\section{Blind search on registered images}\label{sec:blind}

A prediction checked by eye on images is easily confirmed by expectation. \cmd{blindcheck} searches a set of registered frames of any camera (a cube with a time table, or frames on one pixel grid and WCS) for moving sources without any prediction, and writes its notes, with the SHA-256 of the notes and of the input files, before a prediction is read. The frames are put in units of their noise with the background and noise maps of \cmd{extract} (Section~\ref{sec:extract}), and each frame minus the scaled median of the others of its filter removes the static sky. Three searches run on every field: a median shift-and-stack of the difference frames over a grid of displacements in every direction (faint movers), straight-line linking of single-frame detections that are not static (bright and fast movers), and a straight-line fit to every source of the median frame (slow movers, which look static to the other two). Each candidate is then measured on every frame with a fixed-width Gaussian on the frame with the background removed, or on the difference frame when a static neighbour pulls the fit; positions on bright static sources (saturated cores and bleed trails) are refused, the motion is a straight line fitted with $3\sigma$ rejection, and a track must be measured on at least two thirds of the frames and have a median forced S/N of at least 3 on the difference frames. Synthetic movers injected into the difference frames at a few peak S/N per frame and found again through the whole chain give the completeness. \cmd{blindcheck --compare} refuses notes changed after sealing and reports the measured-minus-predicted offsets of every track against an ephemeris file, such as the one written by the \texttt{satellites} plugin (Section~\ref{sec:agents}). Nothing is sent anywhere.

\begin{figure}[tb]
\centering\includegraphics[width=\textwidth]{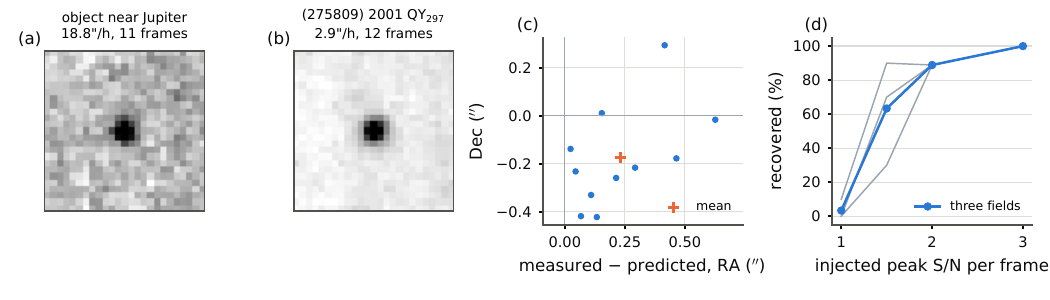}
\caption{\cmd{blindcheck} on three Mosaic~II fields of 2009 August 23. (a, b) Median of the frames at the measured positions of the two tracks: the object near Jupiter (11 frames; not named here) and (275809) 2001~QY$_{297}$ (12 frames); pixel cutouts of $25\times25$ pixels at $0\farcs48$. (c) Measured minus predicted position of the first object on each of its 11 frames, after the notes were sealed; the prediction is the \cmd{satfit} ephemeris from its rows of 2017 and later (cross: mean, $+0\farcs23$, $-0\farcs17$). (d) Fraction of injected movers found through the whole chain, by peak S/N per frame: each field (grey) and the three together (1 of 30, 19 of 30, 24 of 27 and 27 of 27).\label{fig:blind}}
\end{figure}

On three $87''\times87''$ fields cut from twelve exposures of the Mosaic~II camera of the Blanco telescope (2009 August 23, $V$, $B$ and $I$), the search took 4.4~minutes and returned two tracks and nothing else: an object near Jupiter moving at $18.9''$~h$^{-1}$ (11 of 12 frames; the twelfth has a cosmic ray on the track) and the numbered TNO (275809) 2001~QY$_{297}$ at $2.9''$~h$^{-1}$ (12 of 12), which only the slow-mover search finds (at $20\sigma$); these are the two movers that an earlier blind measurement of the same frames, made with the survey's scripts, had found. The completeness through the whole chain is 100\% at a peak S/N of 3 per frame, 89\% at 2, 30--90\% at 1.5 and 0--10\% at 1. Compared after sealing with the \cmd{satfit} ephemeris of the first object, computed from its rows of 2017 and later, the eleven positions lie on average $0\farcs23$ and $-0\farcs17$ from the prediction in RA and Dec ($0\farcs37$ mean separation), as in that earlier measurement ($0\farcs36$). An earlier version reported two false tracks on a saturated star whose core changed from frame to frame and lost the slow mover to one frame fitted on a neighbour; the rules on bright static sources, forced S/N and rejection above were added for those cases, so this run is not a held-out test. Figure~\ref{fig:blind} shows the two tracks, the offsets from the prediction and the completeness.

\section{Outputs}\label{sec:outputs}\label{sec:agents}

\emph{ADES.} \cmd{export-ades} writes the surviving links of a vet output, or the accepted measurements of a forced or extend output, as ADES \citep{ades} PSV files with mid-exposure times, the right station per instrument, one observation block per observer group and the astrometric catalogue of each row; a lint step warns about single observations per night and missing fields, and an optional call to the MPC's validation-only endpoint checks the file. Exporting links needs the links' \nscdr\ identifiers, which name the target's detections, so it asks for them only with \cmd{--allow-ids}; an identifier-free path for undesignated links is still to be written. The code never submits anything: reporting is a human decision, and the documentation lists the checks to make first, including the approval needed for archival DECam observations.

\emph{Machine interface.} Every command writes one JSON document with an explicit verdict string, uses fixed exit codes, offers \cmd{--dry-run} and is idempotent; an optional Model Context Protocol server exposes the main commands as tools. Section~\ref{sec:aiagents} describes these interfaces and the rules that come with them.

\emph{Plugins and many tiles.} Detection sources, extra vetters, commands and exporters are discovered through Python entry points; a vetter can only add vetoes or flags. The first plugin distributed with the code, \texttt{satellites}, fits objects bound to a giant planet (\cmd{satfit}: the Sun and the planetary barycentres of DE440s integrated with REBOUND IAS15, a grid of distance and radial velocity restricted to states bound to the planet, seasons added one at a time) and lists known moons near the rows from JPL Horizons, sending only times and stations (\cmd{satmoons}); REBOUND and the kernel are needed only by the plugin. On two objects near Jupiter with multi-year MPC arcs, which are not named here, \cmd{satfit} finds bound orbits with rms $0\farcs26$ and $0\farcs31$, and Find\_Orb started from those states converges to the same orbits, with planetocentric $a$ equal within 0.013\%; for one of the two Find\_Orb alone, started from the published rows, fitted only one season and missed the planet-bound solution. A larger test used the plugin's fit, frozen at one version, inside a linker of sparse tracklets written for the survey: the MPC tracklets of 107 irregular moons of Jupiter, mixed with 685 tracklets of the Isolated Tracklet File near Jupiter, were linked within a season and then joined across seasons into orbits bound to Jupiter, under rules frozen in a pre-registration before any link was read (later changes only made the code faster and were recorded before any result). The linker recovered 137 of 184 recoverable season links (74\%, on 33 of 59 moons) and 10 of 21 moons with links in two or more seasons (48\%), and every accepted cross-season orbit was of a single moon (16 of 16), as were 99.4\% of the 183 season links. Two controls, one moving every tracklet rigidly by 20--$60''$ and one permuting the seasons, gave no accepted cross-season orbit, while season links of three nights survived the first control, so a season link alone is weak evidence. Run on the 652 Isolated Tracklet File tracklets with no moon label, the same rules gave no cross-season orbit, that is no candidate moon. Since that test the ephemeris of the plugin takes one station per time and integrates the clones once for all times, 8--9 times faster, with positions that differ by at most $5\times10^{-6}$ arcsec. A single-machine tile runner (done-list, stop and status files, disk and failure checks) restarts where it was killed with the same outputs, and a small SQLite coordinator with leases and dependencies supports several machines.

\subsection{Use by AI agents}\label{sec:aiagents}
\os\ is designed so that an AI agent can run it without a person translating its output, and without the agent being able to do what only a person should decide. Four parts of the package serve this.

\emph{One JSON document per command.} With \cmd{--json}, every command writes human text to the error stream and exactly one JSON document to the output stream, for example
\begin{verbatim}
{"schema": "orbitsift/1", "command": "run", "orbitsift": "0.1.0",
 "ok": true, "exit_code": 0, "output": "q/018-08_vet.json",
 "skipped": false, "result": {"verdict": "candidates", ...},
 "error": null}
\end{verbatim}
Every \texttt{result} carries a verdict string, and the reasons behind a verdict are lists of named rules rather than prose (\texttt{vetoed:miss,crtrail}, \texttt{not\_consistent:loo}, \texttt{known:<name>}). Fields are only added within a schema version. The exit codes are fixed (0 result, 1 no result, 2 bad input or a request refused by the privacy rules, 3 network or service error, after which a re-run reuses what was cached, 4 internal error), no command prompts or reads its input stream, an output made from the same inputs is not recomputed, and \cmd{--dry-run} lists the queries, the data volume and the time a command would need before anything is downloaded.

\emph{A Model Context Protocol server.} The optional \texttt{orbitsift-mcp} server \citep{mcp} exposes the main commands as tools (surveying a tile, fitting an orbit, catalogue precovery, forced photometry, libration, dynamical class, the known-object check, the line-of-variations search, the ADES export and the list of plugins). Each tool runs the command-line interface in a subprocess and returns its JSON document, so an agent sees exactly what a user sees and a crash or a long job does not stop the server. The server's own instructions state the ground rules, because an installed server has no rules file in the client's directory.

\emph{Rules shipped with the code.} The repository holds a rules file for agents (\texttt{AGENTS.md}) and an index for language models (\texttt{llms.txt}) that points to the guides, the command reference and the validation report. The rules say that nothing is ever submitted to the MPC and no observation is sent to any service; that a candidate may not be called an object, a discovery or new without at least two new nights fitted with the arc at rms~$\leq0\farcs12$ with a bound orbit, consistent magnitudes and an empty known-object check; that a surviving link is a candidate; and that positions or orbits of unreported candidates are not published. They also give the workflow from a tile to an ADES file, the limits of each public service and the runtimes, and ask an agent that builds something the package does not do to propose it to the user as a plugin, publishing nothing itself; the \texttt{satellites} plugin started this way.

\emph{Guarantees that do not depend on the agent.} The rules are advice; the code enforces the parts that matter. Requests that name a target (class~A in Section~\ref{sec:privacy}) fail with exit code~2 unless the run carries the flag for them, and a strict mode sends only allowlisted requests. All network access passes through one client that spaces requests per host and limits concurrency (Section~\ref{sec:design}), whatever the agent asks. \cmd{export-ades} only writes a file, and the optional validation call to the MPC checks a file without submitting it. An agent can therefore search, vet, fit and extend arcs on its own, while reporting remains a human decision.
\section{Validation}\label{sec:validation}

\subsection{Design}
The offline validation is generated by one script from public \nscdr\ data and JPL Horizons truth stored as fixtures, deposited with the release in the Zenodo archive of the release \citep{orbitsiftzenodo} as two bundles (55~MB, and 98~MB for the multi-year fixture) with their checksums. Tiles and objects were selected on 2026 October 31 from JPL SBDB predictions and the \nscdr\ exposure list alone, by rules written before the linker ran on them. Truth is JPL's orbit, so objects with poor JPL orbits cannot be scored. The static veto, which needs one service query per detection, is not part of the offline run. Every number in Sections~\ref{sec:recall}--\ref{sec:extval} is from the report regenerated at commit 6862af1 (2026 November 30, with a station per catalogue row; fixtures of October 31, the arc-extension fixtures of November 18), which differs from the report of November 20 (commit 3634a2a) only in the controls of one tile (Section~\ref{sec:falselinks}); the floors used by the test suite were set just below the values measured on October 31 and are regression floors, not targets. Sections~\ref{sec:retro}--\ref{sec:hsc} report measurements made with the survey's frozen code on its own data, as stated in each.

\subsection{Blind linking recall}\label{sec:recall}
A known object is linkable if it has a single-night object within $2''$ of its JPL position on at least four nights, three within 40~days. Of 18 linkable object--tile pairs at 25--96~au in 14 tiles, 15 are linked blind and 9 also pass the offline vetoes (Table~\ref{tab:recall}). The six vetoed links are lost to the missing-night veto (four) and the Kepler veto (two); both Kepler losses are links that picked up a foreign detection, because the Kepler test has no outlier rejection. Linking itself loses three.

\begin{deluxetable}{lcccl}
\tabletypesize{\scriptsize}
\tablecaption{Blind linking of linkable known objects (offline, tno mode)\label{tab:recall}}
\tablehead{\colhead{Object} & \colhead{$d$ (au)} & \colhead{$V$} & \colhead{Nights} & \colhead{Result}}
\startdata
2013 NL$_{24}$ & 25.4 & 22.4 & 5 & survives \\
2014 KU$_{101}$ & 35.4 & 21.9 & 5 & not linked \\
2008 NW$_{4}$ & 36.0 & 21.5 & 6 & survives \\
2012 TD$_{324}$ & 36.1 & 22.8 & 5 & survives \\
2014 QX$_{441}$ & 36.3 & 21.2 & 5 & survives \\
2014 HF$_{200}$ & 36.8 & 21.6 & 5 & not linked \\
2011 BQ$_{170}$ & 37.5 & 22.2 & 7 & survives \\
2004 NT$_{33}$ & 38.3 & 20.4 & 4 & vetoed (miss) \\
2005 PU$_{21}$ & 39.2 & 22.6 & 9 & vetoed (miss) \\
2013 PV$_{74}$ (tile 1) & 40.1 & 21.8 & 6 & survives \\
2013 PV$_{74}$ (tile 2) & 40.1 & 21.8 & 5 & vetoed (miss) \\
2014 WA$_{556}$ & 40.1 & 22.3 & 6 & vetoed (Kepler) \\
2013 FA$_{28}$ & 44.1 & 22.7 & 4 & vetoed (miss) \\
2015 BP$_{519}$ & 54.9 & 21.9 & 7 & survives \\
2014 EZ$_{51}$ & 55.4 & 21.4 & 4 & lost in catalogue cuts \\
Gonggong (tile 1) & 87.1 & 21.3 & 11 & survives \\
Gonggong (tile 2) & 87.1 & 21.3 & 9 & vetoed (Kepler) \\
Eris & 95.6 & 18.7 & 15 & survives \\
\enddata
\tablecomments{Nights: \nscdr\ nights within $2''$ of JPL before catalogue cuts. 2014 EZ$_{51}$ counts as not linked (one of four detections removed by a Gaia/Legacy Survey counterpart). Objects near tile edges are tested in each tile they fall in. Full table with rms and the 16 non-linkable objects of the same tiles: the validation report.}
\end{deluxetable}

\subsection{False links}\label{sec:falselinks}
In the control, every night's single-night objects are rotated about the tile centre by their own random angle, so that nothing real lines up across nights while the density and each night's structure stay. In 42 controls of the 14 tiles (40.6~deg$^2$), 2760 links formed (68.0 per deg$^2$) and 12 survived the offline vetoes (0.30 per deg$^2$), none with five or more nights. At this rate about 4.0 chance survivors are expected in the 13.5~deg$^2$ of real tiles, where 5 survivors match no known object: four-night survivors that match nothing are consistent with chance. The rotation leaves the exposure table unrotated and removes every artefact fixed on the sky, so it measures chance alignments only, in tno mode only, and is not a fair null for the missing-night, intra-night and cosmic-ray vetoes; rotating the exposures with the rows lowers the survivors (Section~\ref{sec:newmeas}). Two of the 14 tiles hold Kitt Peak rows (880 of 16{,}479 and 4694 of 27{,}811), which the validation links with their own stations, as \cmd{run} does; before stations were assigned per row, the same report gave identical outcomes for every known object and 10 control survivors instead of 12, the difference coming from one tile. The multi-year stages use a different control, a rigid shift of each night by 20--$60''$ (Section~\ref{sec:multiyear}), which keeps each night's structure and density.

\subsection{Orbits from archival data}\label{sec:orbval}
\begin{figure}[tb]
\centering\includegraphics[width=0.55\textwidth]{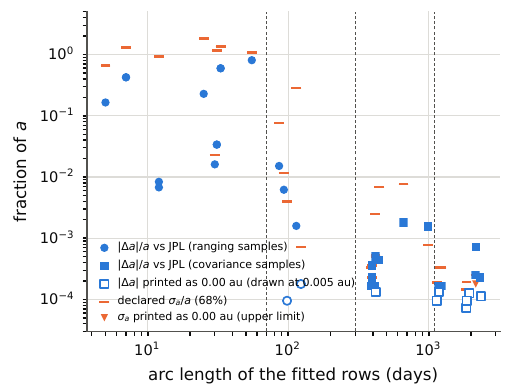}
\caption{Accuracy of orbits fitted to \nscdr\ rows alone against the arc length of the rows, for the 37 fits of Table~\ref{tab:orbits} (11 designated objects; sub-arcs from one link to the full multi-year arc). Blue: $|\Delta a|/a$ against JPL Horizons at the same epoch (circles: uncertainty from ranging samples; squares: from the covariance). Orange: the declared 68\% half-width $\sigma_a/a$. The validation report prints $a$ and $\sigma_a$ to 0.01~au; a difference or width printed as 0.00~au is drawn at 0.005~au (open symbols, triangles), so below about $10^{-4}$ the figure shows upper limits only. Dashed lines: the arc-length bins of the table.\label{fig:orbits}}
\end{figure}

Fits of only the \nscdr\ detections of 11 objects with multi-year arcs (sigma $0\farcs15$, mid-exposure times) were compared with JPL Horizons elements at the same epoch, on sub-arcs of increasing length (Table~\ref{tab:orbits}). Arcs under 70~days do not constrain $a$ and $e$; above 300~days the median $|\Delta a|/a$ is 0.04\% or better (Figure~\ref{fig:orbits}).

\begin{deluxetable}{lcccccc}
\tabletypesize{\scriptsize}
\tablecaption{Orbit accuracy against JPL by arc length\label{tab:orbits}}
\tablehead{\colhead{Arc} & \colhead{Fits} & \colhead{med $|\Delta a|/a$} & \colhead{worst} & \colhead{med $|\Delta e|$} & \colhead{med $|\Delta i|$ ($^\circ$)} & \colhead{med $\sigma_a/a$}}
\startdata
0--70 d & 12 & 19.63\% & 80.8\% & 0.2040 & 0.2739 & 116.47\% \\
70--300 d & 5 & 0.16\% & 1.5\% & 0.0049 & 0.0047 & 1.17\% \\
300--1100 d & 9 & 0.04\% & 0.2\% & 0.0017 & 0.0007 & 0.06\% \\
$>$1100 d & 11 & 0.01\% & 0.1\% & 0.0001 & 0.0001 & 0.01\% \\
\enddata
\tablecomments{Heliocentric osculating ecliptic elements; $\sigma_a/a$ is the declared 68\% half-width of 400 samples (ranging under 300~days, covariance above). No fit failed to find a bound orbit.}
\end{deluxetable}

\subsection{Calibration of the declared uncertainty}\label{sec:calib}
For each fit and element, the fraction of samples below the JPL value should be uniform if the uncertainties are honest. Overall, JPL's $a$, $e$, $i$ fall inside the central 68\% interval in 68\% of 111 cases and inside the 99.7\% interval in only 93\%; for full multi-year arcs the figures are 64\% and 82\% (Table~\ref{tab:calib}). The covariance has no term for the model error of two-body motion, so the sampled uncertainties are calibrated for single-season arcs and too narrow for multi-year arcs. Raising the astrometric weight in quadrature does not repair this: with a floor of $0\farcs30$ the full arcs reach only 82\% and 91\% coverage, while the two-season arcs become too wide (93\% in the 68\% interval). The error is that of the two-body model, which grows with the arc, not noise. For arcs longer than a year I therefore use Find\_Orb with the DE440 ephemeris and planetary perturbations (Section~\ref{sec:orbit}): on the same rows and weights, its 1$\sigma$ uncertainties hold JPL's $a$, $e$, $i$ inside the 68\% and 99.7\% intervals in 82\% and 100\% of the full arcs (11 fits) and in 96\% and 100\% of the two-season arcs (9 fits), and the median $|\Delta a|/a$ of the full arcs falls from 0.012\% to 0.006\%. These figures use Find\_Orb's Gaussian uncertainties at the epoch of the JPL elements, while those of the internal fit come from the quantiles of its samples.

\begin{figure}[tb]
\centering\includegraphics[width=\textwidth]{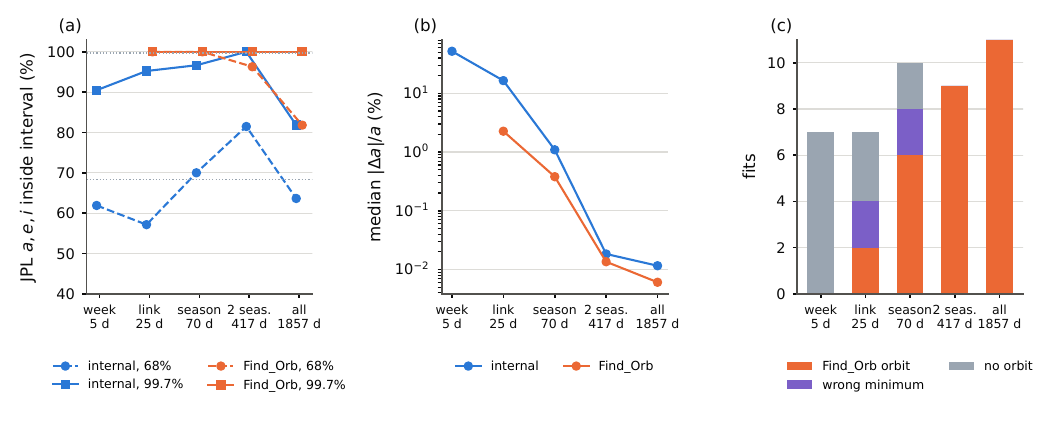}
\caption{The internal two-body fit against Find\_Orb (DE440, planetary perturbations, default settings, no starting orbit) on sub-arcs of the 11 orbit-validation objects, with the same \nscdr\ rows and $0\farcs15$ weights; the labels give the median arc length of each class. (a) Fraction of the JPL $a$, $e$, $i$ inside the 68\% (dashed) and 99.7\% (solid) intervals: for the internal fit the quantiles of 400 samples, for Find\_Orb its $1\sigma$ and $3\sigma$; Find\_Orb points count only the fits that converged to the right minimum. (b) Median $|\Delta a|/a$ against JPL. (c) Outcome of the Find\_Orb fits: an orbit, a wrong minimum ($e\geq1$ or $|\Delta a|/a>20\%$), or no orbit. The internal fit returned a bound orbit in all 44 cases. Designated objects only.\label{fig:arclength}}
\end{figure}

Figure~\ref{fig:arclength} extends the comparison to shorter arcs of the same objects: a week (the first window of at most eight days with three nights; median 5~days), the link (median 25~days), one season (70~days), two seasons (417~days) and the full arc (1857~days). Find\_Orb was run with its default settings and no starting orbit. On arcs of a week it returned no orbit for any of the 7 objects; on links it fitted 2 of 7 (3 without an orbit, 2 in a wrong minimum, one of them parabolic), and on single seasons 6 of 10 (2 without an orbit, 2 in a wrong minimum, at $a=66.5$ instead of 44.4~au and parabolic). Where it converged on these short arcs its intervals held the JPL values, but the internal fit, which always returned a bound orbit, is the one that covers every arc: its 99.7\% intervals hold 90\%, 95\% and 97\% of the JPL $a$, $e$, $i$ for weeks, links and seasons, with median $|\Delta a|/a$ of 52\%, 16\% and 1.1\%. From two seasons on, Find\_Orb converged on every object (20 of 20 fits), held all JPL values within its 99.7\% intervals and gave the smaller $|\Delta a|/a$ (0.014\% and 0.006\% against 0.018\% and 0.012\%). The data therefore support switching from the internal fit to Find\_Orb once an arc spans two seasons (two oppositions, a year or more), and keeping the internal fit and its ranging samples below that; a Find\_Orb start from the internal orbit, which the backend accepts, was not tested on the short arcs. \cmd{fit} now does this by default (\cmd{--backend auto}): an arc with rows in two or more seasons (a new season after a gap of more than 120~days; configuration key \texttt{findorb\_min\_seasons}) is fitted by Find\_Orb when it is installed, and otherwise by the internal fit with the warning \texttt{long\_arc\_internal\_fit}; shorter arcs are fitted internally as before. The other commands that fit orbits keep the backend they are given, because they draw clones at the epoch of the arc.

\begin{deluxetable}{lccc}
\tabletypesize{\scriptsize}
\tablecaption{Coverage of JPL elements and next-season positions\label{tab:calib}}
\tablehead{\colhead{Arc} & \colhead{Fits} & \colhead{$a,e,i$ in 68\% / 99.7\%} & \colhead{Next season in 68\% / 99.7\%}}
\startdata
link & 7 & 57\% / 95\% & 100\% / 100\% of 6 \\
season & 10 & 70\% / 97\% & 100\% / 100\% of 9 \\
2 seasons & 9 & 81\% / 100\% & 62\% / 100\% of 8 \\
all & 11 & 64\% / 82\% & --- \\
\enddata
\end{deluxetable}

\subsection{Astrometry}\label{sec:astrometry}
\nscdr\ positions of 333 detections of 54 known objects are $0\farcs129$ rms per coordinate from JPL Horizons (median per object $0\farcs087$). Forced measurements on DECam CCDs: 12 of 14 measurements of 4 objects pass the default acceptance, with $0\farcs031$ rms per coordinate from JPL (worst offset $0\farcs071$). JPL's own ephemeris error is included in both.

\subsection{Catalogue precovery}
From short arcs of two objects (2011 MV$_{11}$, 33~d; 2014 QX$_{441}$, 12~d), \cmd{precover} recovered 5 of 6 true archival nights with no false point. This is a recall check on two objects; the false-positive side is measured only in the survey (Section~\ref{sec:precover}).

\subsection{Dynamics}
Six resonant objects (three Neptune Trojans and three plutinos) were integrated from their JPL orbits with 20 near-identical clones for 100~kyr; all clones librate, with centres and amplitudes close to published values (Table~\ref{tab:dyn}). This tests the integrator and the resonant-angle analysis, not the classification of uncertain orbits. In the 10-Myr classification, Pluto (system barycentre) comes out 3:2 resonant in 11 of 11 orbits under both rule sets, and the integration is bit-identical to the survey's script on the same input.

\begin{deluxetable}{lcccl}
\tabletypesize{\scriptsize}
\tablecaption{Libration of known resonant objects (100~kyr)\label{tab:dyn}}
\tablehead{\colhead{Object} & \colhead{Resonance} & \colhead{Centre ($^\circ$)} & \colhead{Amplitude ($^\circ$)} & \colhead{Literature}}
\startdata
2005 TN$_{53}$ & 1:1 & 59.1 & 9.5 & 58, 8 \\
2001 QR$_{322}$ & 1:1 & 67.0 & 31.0 & 66, 25 \\
2006 RJ$_{103}$ & 1:1 & 60.4 & 6.6 & 59, 7 \\
Pluto & 3:2 & 177.2 & 83.1 & 180, 82 \\
Ixion & 3:2 & 173.2 & 58.7 & resonant, 180 \\
Orcus & 3:2 & 184.1 & 70.3 & resonant, 180 \\
\enddata
\tablecomments{Literature: Trojans, mean libration centre and amplitude of 100 clones over 10~Myr from \citet{lykawka2011}; Pluto from \citet{yutremaine1999}; for Ixion and Orcus only the centre about which the 3:2 resonant angle librates.}
\end{deluxetable}

\subsection{Arc extension}\label{sec:extval}
\begin{figure}[tb]
\centering\includegraphics[width=\textwidth]{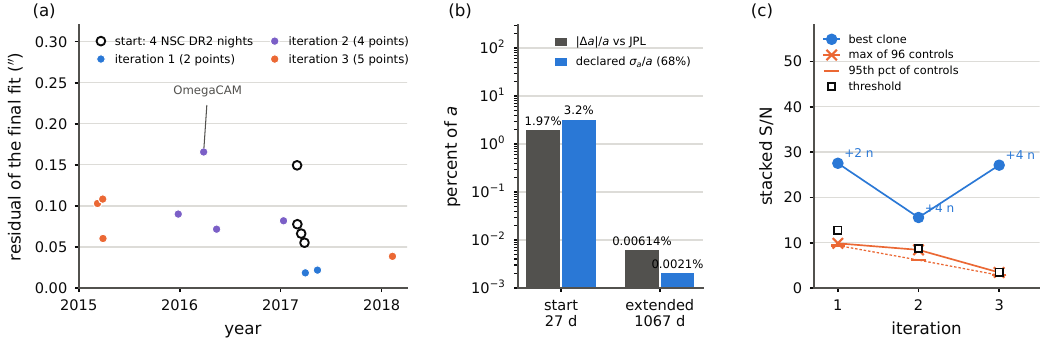}
\caption{The arc-extension benchmark on the Centaur 2015~BH$_{518}$, replayed offline from its recorded fixtures (the replay reproduces Table~\ref{tab:extend} and the 11 points). (a) Residuals of the final fit at every point of the 1067-day arc, by the iteration that added it; the start is four \nscdr\ nights of a 27-day arc. The new points lie $0\farcs016$--$0\farcs33$ from JPL Horizons. (b) $|\Delta a|/a$ against JPL and the declared 68\% half-width $\sigma_a/a$ from 2000 orbit samples, for the start arc (ranging samples) and the extended arc (covariance samples). (c) The stack decision of each iteration: the best clone against the maximum and the 95th percentile of the 96 control tracks and the acceptance threshold $\max(P_{95},1.5\,P_{90})$; labels give the new nights.\label{fig:extend}}
\end{figure}

From a 27-day, four-night \nscdr\ arc of the Centaur 2015 BH$_{518}$, \cmd{extend} added 11 points on 10 new nights (9 DECam, 1 OmegaCAM), none more than $1''$ from JPL, in three iterations (Table~\ref{tab:extend}); the arc grew to 1067~days and $|\Delta a|/a$ against JPL fell from 2.0\% to 0.006\% (rms $0\farcs087$; offsets from JPL median $0\farcs100$, maximum $0\farcs330$). The second forced pass found all 11 points again; leave-one-night-out passed 7 new nights and left 3 undecided (masked). One point was rejected by the rules although it was within $1''$ of JPL. This is a single object; it shows that the loop works, not how often it accepts a false object. Replayed offline from the recorded fixtures, the run gives the same points (Figure~\ref{fig:extend}); the final $|\Delta a|$ is about three times the declared 68\% half-width of $\sigma_a$, as expected from Section~\ref{sec:calib} for a multi-year arc.

The benchmark moved with three fixes made while the release was prepared, and the history belongs to the result. The original recording (October 31) gave 7 nights over 1217~days. Re-recorded after the background-map fix of Section~\ref{sec:extract}, it gave 6 nights over 775~days (iteration 3 lost a 2019 night; whether from the fix or from changed archive answers was not separated). The rule that the best clone must beat every counted control changed nothing on that recording: the one control above the best clone in iteration 2 (S/N 16.6 against 15.6) was an extended source and was dropped. The magnitude-aware Legacy Survey mask then unmasked two nights and reached two more, giving the present 10. The 2019 night is still not reached with the frozen limits of three iterations and eight exposures per iteration; changing those limits after seeing this result would be tuning on the benchmark.

\begin{deluxetable}{cccccc}
\tabletypesize{\scriptsize}
\tablecaption{\cmd{extend} iterations on 2015 BH$_{518}$\label{tab:extend}}
\tablehead{\colhead{Iteration} & \colhead{Exposures stacked} & \colhead{Best clone S/N} & \colhead{Max of 96 controls} & \colhead{Threshold} & \colhead{New nights}}
\startdata
1 & 3 & 27.5 & 9.9 & 12.7 & 2 \\
2 & 8 & 15.6 & 8.4 & 8.7 & 4 \\
3 & 8 & 27.1 & 3.4 & 3.5 & 4 \\
\enddata
\tablecomments{20{,}000 clones per iteration; fixtures recorded on 2026 November 18. ``Max of 96 controls'' is after dropping controls that fail the point tests.}
\end{deluxetable}

\subsection{Retrograde orbits through the multi-year rule}\label{sec:retro}
A linker tuned on known objects, which are almost all prograde, may lose retrograde ones. I tested this with injections into the real catalogue rows of one block of 140 tiles (RA 300--$330^\circ$, Dec $-20$ to $-10^\circ$), run through the survey's frozen multi-year chain (seeds, catalogue and growth under rule A2) unchanged; the identity of the run with the reference machine was checked on a test block. Twenty-one batches held 63{,}000 retrograde orbits ($i=100$--$170^\circ$, $a=10$--60~au, $e=0$--0.5) and 63{,}000 prograde twins with the same position, plane, $a$, $e$ and heliocentric distance but opposite motion ($i'=180^\circ-i$), on the real sky and on a shifted sky. The pre-registered decision was a McNemar test on twin pairs in which both members were discoverable at 25--80~au (Table~\ref{tab:retro}): there is no retrograde loss ($p=0.42$ on the real sky, 0.46 on the shifted sky).

\begin{deluxetable}{lcccccc}
\tabletypesize{\scriptsize}
\tablecaption{Retrograde injections and their prograde twins (21 batches)\label{tab:retro}}
\tablehead{\colhead{Sky} & \colhead{Pairs} & \colhead{Both} & \colhead{Twin only} & \colhead{Retrograde only} & \colhead{Neither} & \colhead{$p$}}
\startdata
real & 396 & 90 & 97 & 85 & 124 & 0.42 \\
shifted & 396 & 88 & 98 & 87 & 123 & 0.46 \\
\enddata
\end{deluxetable}

\begin{figure}[tb]
\centering\includegraphics[width=\textwidth]{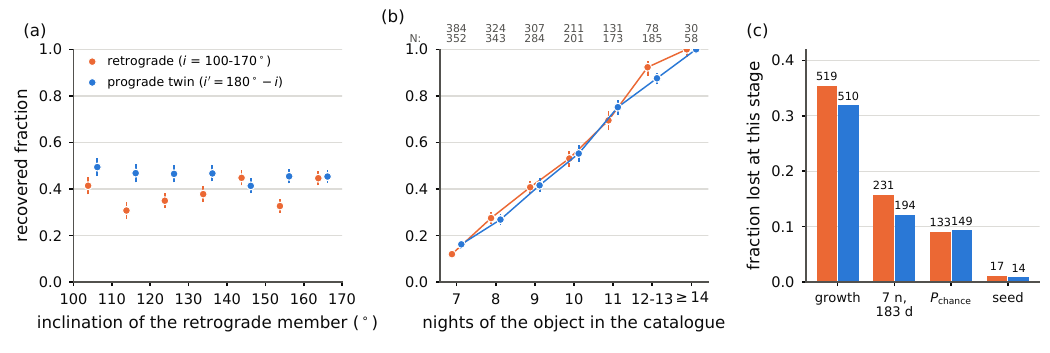}
\caption{Retrograde injections and their prograde twins through the frozen multi-year chain on the real sky (21 batches; discoverable objects at 25--80~au: 1465 retrograde, 1596 twins). (a) Recovered fraction by the inclination of the retrograde member; its twin has $i'=180^\circ-i$. (b) Recovered fraction by the number of nights the object has in the catalogue rows; the counts above the panel are retrograde objects (upper) and twins (lower) per bin. Retrograde objects cross the block faster and fewer of them collect many nights; at equal nights the two are recovered alike. (c) First stage at which a discoverable object was lost, as a fraction of the discoverable objects, with the counts. Error bars: 68\% Wilson intervals. Synthetic orbits only.\label{fig:retro}}
\end{figure}

Over all discoverable injections in the block, 565 of 1465 retrograde objects (38.6\%) and 728 of 1596 twins (45.6\%) were recovered. The difference is sky coverage, not a gate: retrograde objects cross the block faster and collect fewer nights, and reweighted to the twins' distribution of nights their recall is 43.5\% (about $1\sigma$ from 45.6\%\est). The losses are distributed alike: growth (519 retrograde, 510 twins), the in-growth final rule of seven nights and 183~days (231, 194), the chance rule (133, 149), seeding (17, 14). Recall rises with the number of nights, from about 20\% at 7--9 nights to over 90\% at 12--16, alike for both directions of motion (Figure~\ref{fig:retro}). No final candidate formed from rows without an injection in any of the 84 runs. The dense single-season core, run on the same injections, links 773 of 1056 linkable retrograde object--tile pairs (73.2\%) and 976 of 1338 twin pairs (72.9\%). Known retrograde objects that no pipeline of the survey found all lie at 10.6--20.4~au, inside the distance where every pipeline is blind by design for prograde objects too. The test covers one region within about $10^\circ$ of the ecliptic, objects of constant brightness and the survey's detection model, and \nscdr\ detects nothing in it beyond $V\approx23.5$.

\subsection{A second regime: main-belt asteroids}\label{sec:mba}
The same catalogue rows are dominated near opposition by main-belt asteroids, which move a degree or more per week and need a different linker. A survey script built on the package's two-body fit (not yet part of the package) links them in the survey's own catalogues of 2020--2026 DECam exposures: same-night tracklets of two exposures 4--120~min apart at 0.1--$1\fdg5$ per day, pairs and then triples of tracklets within 14~days, pre-filters on a quadratic fit and a coarse orbit scan, and a final two-body fit at 1.4--6~au with rms $\leq0\farcs2$. Known objects are identified locally from MPCORB with an $N$-body propagation (a link is known when two of its tracklets match one orbit within $2''$ and $0.03^\circ$ per day). The control shifts each night by 20--$60''$.

\begin{figure}[tb]
\centering\includegraphics[width=\textwidth]{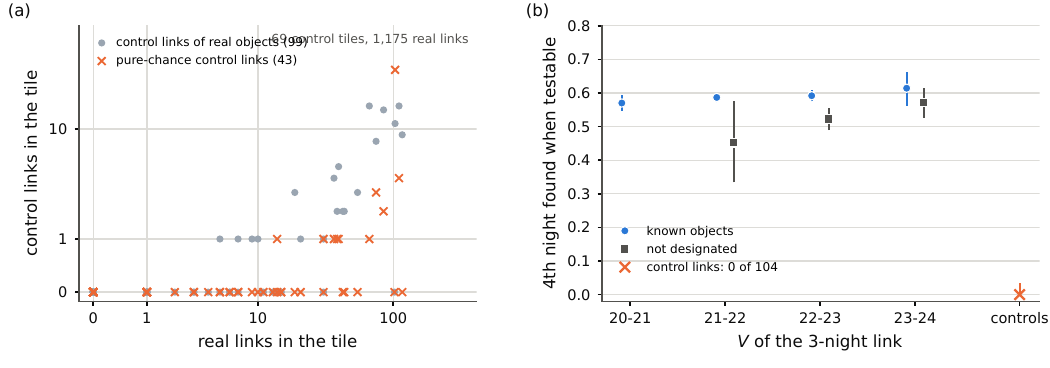}
\caption{The main-belt regime as a test of the control machinery (counts only). (a) Real and control links in each of the 69 control tiles, every 20th production tile rerun with each night shifted by 20--$60''$. Grey: control links of real objects whose shift the three-night fit absorbed; orange: pure-chance control links (fewer than half of their rows from one real link). Zero is drawn at the left and bottom edges. (b) Fraction of three-night links that found a fourth night in the catalogue when a deep enough exposure covered the prediction, by magnitude, for known objects and for links of no designated object, and for the control links: 0 of 104 (95\% upper limit 3.6\%). Error bars: 95\% Wilson intervals; bins with fewer than 20 testable links are not drawn.\label{fig:mba}}
\end{figure}

In a pilot of 9 tiles (13.7~deg$^2$) the linker recovered 707 of the 713 known objects it could link (99.2\%), and the controls left 6 pure-chance links in all 9 tiles. The production run covered 1380 of 1424 tiles with at least three paired nights within 14~days (263.8 million rows, 18.5 million tracklets) and returned 22{,}159 distinct links, of which 18{,}692 are known objects. The controls, every 20th tile (69 tiles, 1175 real links), held 142 links; 99 of them were real objects whose shift the three-night fit absorbed, and 43 (3.7\% of real links) were pure chance, 28 of these from one dense tile (0.22 per tile without it). None of the 142 control links found a fourth night in the catalogue, while known three-night links found one on 59--61\% of the occasions when a deep exposure covered the prediction (Figure~\ref{fig:mba}). The run needs memory that grows with the number of same-night row pairs: four heavily observed tiles failed at a 30~GB limit and a fifth was stopped at 85~GB.

\begin{figure}[tb]
\centering\includegraphics[width=0.5\textwidth]{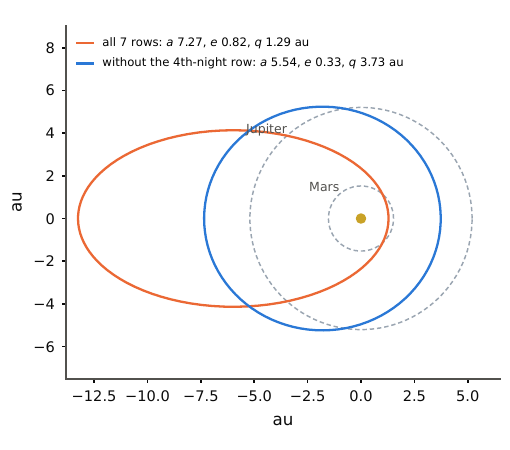}
\caption{A main-belt link whose class rests on one catalogue row: the Find\_Orb orbit of all seven rows (orange, $q=1.29$~au, a near-Earth object) and of the six rows that remain without the fourth-night row, which shows no source on its image (blue, $q=3.73$~au). Orbit shapes only, each in its own plane with the perihelion placed along $+x$ by convention; the dashed circles are the orbits of Mars and Jupiter, for scale.\label{fig:neo}}
\end{figure}

The lesson of this regime is about orbits, not links. Orbits from arcs of 3--9 days are often degenerate, and a single row can decide the class. One link of seven rows was classified as a near-Earth object (Find\_Orb with DE440 on all seven rows: $a=7.27$~au, $e=0.82$, $q=1.29$~au, rms $0\farcs12$). On the images, the four rows of its second and third nights were real (S/N 6.9--17.9, controls 0--1 of 24, static test clean), but the fourth-night row, which the linker had added from the catalogue, showed no measurable source; without it the six rows of the first three nights fit $a=5.54$~au, $e=0.33$, $q=3.73$~au (rms $0\farcs17$; Figure~\ref{fig:neo}). A short-arc class must therefore be checked by refitting without each row and by measuring every row on its image, and a class that rests on one catalogue row is not a result. The main-belt run is a test of the linking and control machinery on a population with a nearly complete truth list; it does not validate the outer Solar System vetoes, which it does not use.

\subsection{Deeper archives: Subaru HSC}\label{sec:hsc}
\begin{figure}[tb]
\centering\includegraphics[width=\textwidth]{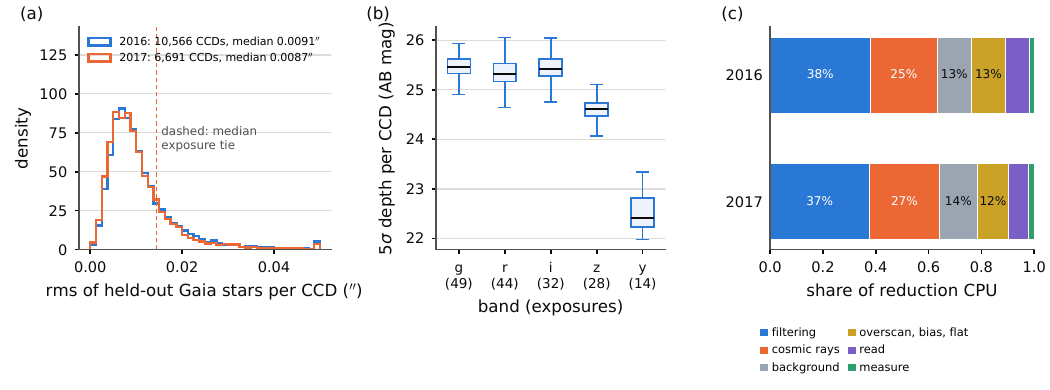}
\caption{The local reduction of Subaru HSC raw frames on one box (167 exposures, 17{,}368 CCDs, 2016 and 2017). (a) Per CCD, the rms of Gaia DR3 stars held out of its TAN-SIP solution, by season; dashed: the median Gaia tie of the exposures. (b) $5\sigma$ point-source depth per CCD by band, with the number of exposures (boxes: quartiles; whiskers: 1.5 times the interquartile range). (c) Share of the reduction CPU by stage, summed over the exposures of each season.\label{fig:hsc}}
\end{figure}

\cmd{extend} prepares requests for Subaru Hyper Suprime-Cam frames, which are often the deepest data on a field. The survey reduced such frames with its own script, which applies the same steps as the package's connector (Section~\ref{sec:extend}). On one CCD of a 200-s $i$ exposure of 2016 April 2, the packaged connector (overscan, gain, the median of three dome flats, the Gaia TAN-SIP refinement and the Gaia tie of \cmd{extend}, on a $260''$ cut) places the 185 sources of the survey's catalogue with S/N~$>30$ in the cut within a median $0\farcs0007$ and $0\farcs0017$ of the survey's positions, with a robust scatter of $0\farcs014$ and $0\farcs011$ per coordinate and a 90th percentile of $0\farcs042$; both ties use the same Gaia DR3 stars. The fluxes agree in the median for 30 point sources at 22.1--23.6~mag but scatter by 0.11~mag about it, more than the noise; the two codes measure flux differently (a free Gaussian fit against the survey's own photometry), and the difference has not been traced to the pixels. On one box observed in 2016 and 2017, 167 exposures (17{,}368 CCDs, 52 million rows) reduced with no CCD error and no bad exposure; the Gaia tie has a median residual of $0\farcs0144$ (2016) and $0\farcs0145$ (2017), and the median $5\sigma$ depth per CCD in $r$ is 25.5 (2016) and 25.2 (2017) (Figure~\ref{fig:hsc}). The reduction costs 2.35 core-s per CCD on 5 processes and 2.75--3.47 core-s per CCD on 16 processes of a 10-core desktop shared with other work; filtering and cosmic-ray cleaning take 38\% and 26\% of it. A three-night tracklet rule frozen before the data were read (rule Q) produced no three-night group in six controls per season (51.5~deg$^2$ of controls in 2016, so fewer than 0.058 per deg$^2$ at 95\%), and recovered 234 of 278 (84\%) and 147 of 193 (76\%) held-out synthetic objects at 30--80~au and $r=22.5$--24 in the two seasons. Joining seasons, 6944 fits of rotated-control pairs passed none, and two of three designated objects with groups in both seasons were joined. Two-to-four-day HSC arcs are too short for the catalogue routes of Section~\ref{sec:precover} to find their other oppositions in DECam data: \cmd{lov} found 1 of 6 known positives, with a strong-hit rate equal to its controls'. Rule Q and the HSC chain are survey code; their port is planned.

\subsection{Measurements made in the survey}\label{sec:survey}
\begin{figure}[tb]
\centering\includegraphics[width=\textwidth]{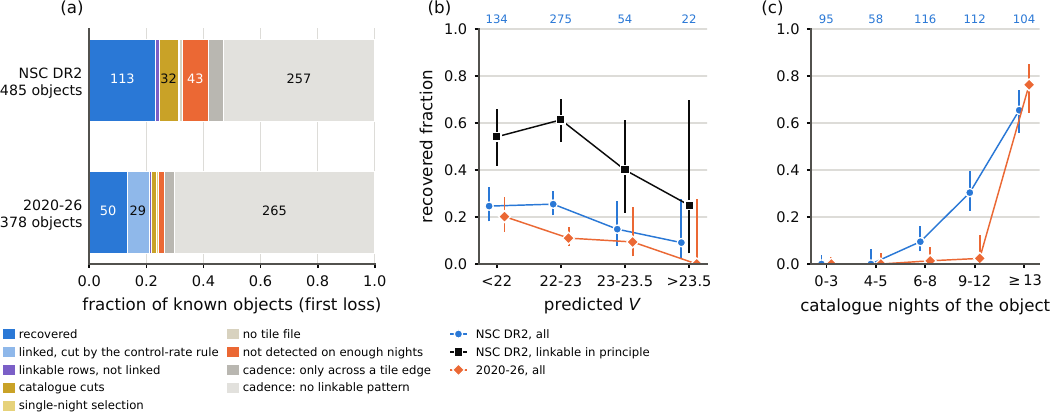}
\caption{Where known objects are lost, in a census of the survey's production linkers against designated TNOs and Centaurs with secure orbits at 25--80~au (one half of a split made before any matching: 485 objects that fall on a live \nscdr\ CCD at least once, and 378 for the survey's own 2020--2026 DECam extraction). (a) First stage at which each object stops being recoverable, with the counts of the largest classes. (b) Recovered fraction by predicted $V$, for all objects and, for \nscdr, for the objects linkable in principle under the production rule; the numbers above the panel are the \nscdr\ objects per bin. (c) Recovered fraction by the number of nights with a raw catalogue detection. Error bars: 95\% Wilson intervals.\label{fig:funnel}}
\end{figure}

Several properties were measured on the full survey with the scripts from which the corresponding modules were ported, most of them in its first version \citep{cerati2026v1}. They are summarised here because they bear on the method; their reproduction with the packaged code is listed in Section~\ref{sec:planned}.
\begin{itemize}
\item Linker efficiency over the full-sky pass: 96\% (263 of 274 object--tile pairs), 75\% after the vetoes. The end-to-end recall of known objects given in version 1 (7.4\%) was withdrawn in version 4 \citep{cerati2026survey}: its denominator counted objects whose arcs were too short to predict them to the matching tolerance.
\item Distant objects: of 307 known objects observed beyond 55~au, 27 have at least four good \nscdr\ nights and 11 of these were linked and survived the vetoes, out to 96~au.
\item Injections: of 320 synthetic bound movers added to the real detections of one tile, those at 350, 600 and 1000~au with at least four detected nights were recovered in 25/25, 25/26 and 21/22 cases.
\item False confirmations: in the archival image search, 0 of 11{,}467 control clouds were confirmed; in catalogue precovery verified by image checks, 7 of 320 shifted links (2.2\%).
\item Leave-one-night-out re-measurement: 629 of 668 measurable nights survived (median miss of the blind prediction $0\farcs13$).
\item Unused-exposure test: candidates detected on 99.2\% of unused exposures against 6.1\% at control positions.
\item Multi-year rule and seeded recovery: held-out recall, shifted-sky controls over the footprint and purity by number of nights, as summarised in Sections~\ref{sec:multiyear} and \ref{sec:recover}.
\item Precovery of Rubin discoveries and recovery of known distant bodies in the public Rubin alerts, each tested with rotated or shifted controls, are reported in \citet{cerati2026rubin}.
\end{itemize}
A later census of the survey's production linkers, against a truth set of designated objects with secure orbits at 25--80~au split in two halves before any matching, shows where known objects are lost (Figure~\ref{fig:funnel}). Of the 485 objects of one half that fall on a live \nscdr\ CCD at least once, 113 (23\%) were recovered. Cadence alone removed 257 (no linkable pattern of nights even with perfect detection) and 26 more were linkable only across a tile edge; 43 were not detected on enough nights, 6 lacked a tile file, 34 were removed by the single-night selection and the catalogue cuts, and 6 had linkable rows but no link. Of the 191 objects linkable in principle under the production rule, 107 (56\%) were recovered.

\begin{figure}[tb]
\centering\includegraphics[width=\textwidth]{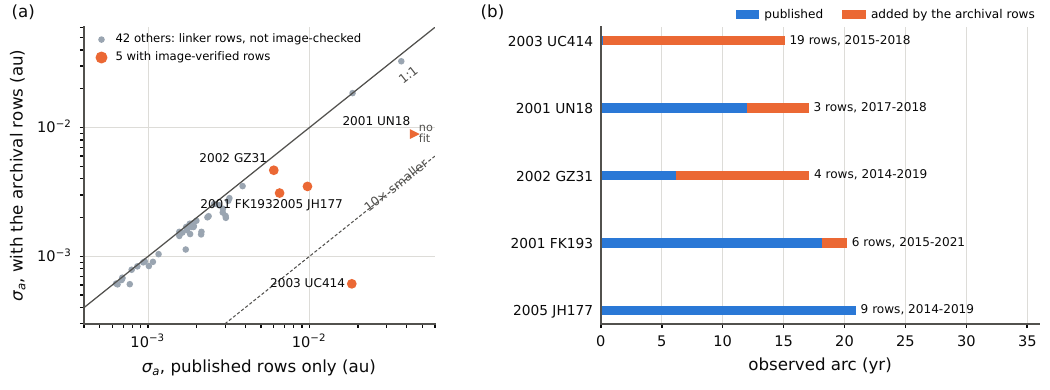}
\caption{Archival rows and the orbits of designated TNOs discovered at Kitt Peak (695) or CTIO (807) in 1998--2005 and matched by the survey's linkers (Find\_Orb with DE440). (a) $\sigma_a$ from all published optical rows against $\sigma_a$ with the archival rows added: grey, 42 objects whose linker rows were not checked on the images; orange, the five whose rows were checked, refitted with the verified rows only. 2001~UN$_{18}$ has no non-degenerate fit from the published rows and is drawn at the right edge. (b) Observed arc of the five before and after; the labels give the verified archival rows and their years.\label{fig:desera}}
\end{figure}

Rows that the linkers attach to designated objects are also a by-product worth reporting (Figure~\ref{fig:desera}). For 53 TNOs discovered at Kitt Peak or CTIO in 1998--2005 and matched by the linkers, adding the archival rows to the published ones never increased $\sigma_a$ in a joint Find\_Orb fit, and for objects with long published arcs it reduced it by at most about 1.5 times. For five objects whose rows were checked on the images it reduced $\sigma_a$ by 1.3 to 30 times, or gave the first non-degenerate orbit (2001~UN$_{18}$).

\subsection{Validation of the confirmation test}\label{sec:confirmval}

The stack rule was designed on one half of the survey's first round and quoted on the other (16 of 25 known objects and 0 of 55 false links pass). It was then run on 127 known objects and 127 twins that had not been used in its design (78/127 and 0/127). The package reproduces those counts identically from the survey's stored measurements (tests I1--I3 below).

A new held-out test measured the package itself. The sample was the links of one survey run that matched designated objects, excluding every object measured in either earlier round: 258 objects. They were split by the parity of the SHA-1 hash of the designation, and the first 60 of each half in hash order were run. For the first 20 of each half the full chain ran too: row checks, joint fit, leave-one-opposition-out and the known-object check. The design, the code version and the counting were frozen in a pre-registration before any measurement of the second half. Half A was used only to look for bugs (none was found, so half B ran the same code), and half B was read once. The orbit and clones of each object came from its own catalogue rows, never from its MPC orbit.

\begin{deluxetable}{lcc}
\tabletypesize{\scriptsize}
\tablecaption{Held-out validation of \cmd{confirm} on designated objects\label{tab:confirmval}}
\tablehead{\colhead{Quantity} & \colhead{Half A} & \colhead{Half B}}
\startdata
Objects run (errors, incomplete) & 60 (0, 1) & 60 (0, 1) \\
Testable known objects (two or more measured nights) & 45 & 50 \\
Stack test passed & 36 (80\%) & 43 (86\%; 73--94\%) \\
\quad predicted total S/N $<7$ & 0/0 & 0/1 \\
\quad predicted total S/N 7--12 & 3/3 & 2/4 \\
\quad predicted total S/N $\geq12$ & 33/42 & 41/45 \\
Twins passed / testable & 0/176 ($<1.7\%$) & 1/200 (0.5\%; $<2.4\%$) \\
Null tracks meeting the flux part & 1/1818 & 1/1758 ($<0.27\%$) \\
Full chain: \texttt{stack\_confirmed} / \texttt{not\_confirmed} & 12 / 8 & 17 / 3 \\
Full chain: identified as the right object & 20/20 & 20/20 \\
\enddata
\tablecomments{Half A was used to look for bugs and half B was read once. Ranges are 95\% binomial intervals; upper limits are one-sided at 95\%. The full chain ran on the first 20 objects of each half. Identification counts both \texttt{known:} and \texttt{possible:} verdicts that name the object.}
\end{deluxetable}

On half B the stack test found 43 of the 50 testable known objects (86\%). One of the 200 testable twins passed (0.5\%; the 95\% upper limit is 2.4\%), and 1 of 1758 null tracks met the flux part of the rule. Half A gave 36/45, 0/176 and 1/1818, consistent within the binomial errors. Almost all testable objects had a predicted total S/N above 12 (45 of 50 in half B), so the efficiency below that is not constrained by this sample. In the full chain the known-object check named the right object for all 40 objects: 32 as \texttt{known:} and 8 as \texttt{possible:}, where the internal two-body fitter could not close a long published arc and Find\_Orb is needed. None of the 40 reached \texttt{full\_bar} or \texttt{probable}, as expected: every object is known, and no registry was given. Apart from the identity item, the bar items that failed in half B were the two unused-night requirements (six objects each), the joint-fit rms in one case ($0\farcs154$) and the completeness item in one run.

Half B took 15~hours on one NOIRLab stream (a second stream ran 7 of the 60 objects until the archive's first error, when it stopped as pre-registered), about a quarter of an hour per object for up to twelve stack exposures, four twins and, for the full chain, the row checks with their static exposures. Each CCD is about 32~MB.

The three per-row tests were measured afterwards on the rows of the 40 full-chain objects, re-measured on their cached CCDs (767 rows that pass the image check). The test for rows sharper than the stars removes real rows at low S/N: 30 of 171 at S/N 5--7 (17.5\%; 95\% interval 12--24\%), 15 of 218 at 7--10 (6.9\%), 2 of 238 at 10--20 and none of 113 above 20, and 32 of the 40 objects lose at least one row. The same-night motion test failed none of 33 testable pairs, and the brightness test removed 2--4\% of the rows in every S/N bin. On 19 rows of links shown false on the images (cosmic rays and other rows of false links, S/N~$\geq5$) the same test caught 13 (68\%; 95\% interval 43--87\%). The first test therefore costs real rows of faint objects without catching all artefacts; a cut that depends on S/N (below S/N 10 a width ratio under 0.65 alone) would lose 8 of 740 real rows (1.1\%) and catch 17 of the 19, but the artefact sample is small and the preset was not changed. False links come from the linker's shifted-sky control runs. Each control link is run through the whole command in its own shifted sky: every frame is fetched for the real position, and its solution is moved by the shift of its night, so the link's rows fall on the sources it was built from. Search mode is off, so the path in which search-mode rows add an unused night is not covered. A first run crashed on most control links, which keep fewer than three rows, and it let an exactly determined three-row fit pass the fit item. After these were fixed, none of the first 40 of 162 control links, taken in a fixed hash order, reached \texttt{probable}, \texttt{stack\_confirmed} or \texttt{full\_bar}, with either preset. The one-sided 95\% limit is 7.2\% for each tier, and the run continues to 162 links. The statement in Section~\ref{sec:extend} that the false-positive rate of \cmd{extend} has not been measured remains true.

The identity tests replay the survey's own results from its stored files:
\begin{enumerate}
\item the round-2 verdicts of all 381 measured tracks (154 passes; 78/127 known objects, 0/127 twins): identical;
\item the design of the stack rule on both halves of round 1 (16/25, 0/55 and 3 of about 2400 null tracks per half): identical;
\item the round-1 table with the round-1 rule kept as a test function: identical;
\item the exposure plan of round 2: 213 of 254 plans identical; the others select more exposures with the same predicted magnitude and fit rms, and the same 213 come out with the survey run's older orbit module and with its nominal orbits, and the absolute magnitudes agree, so the difference lies in the exposure selection itself (not resolved);
\item the forced measurement of one designated object on three CCDs: not identical. The forced S/N differ by 0.1, 3.1 and 4.5\% (tolerance 0.5\%) and one shifted control agrees exactly; the survey run tied the frames to Gaia stars from a cone around each pointing, the package to its fixed grid of Gaia cells, and on one CCD this changes the calibration stars (5 against 7) and the zero point by 0.30~mag;
\item the per-row decisions, joint fits and leave-one-opposition-out results behind the survey's 23 registered objects with Find\_Orb: identical, all 23 at \texttt{full\_bar}, and the reference cases fail on the items recorded by hand;
\item three CFHT detections of one object measured from another archive, its joint fit and the timing offsets of the CFHT headers: identical within the stated tolerances;
\item the rotated control of a Rubin comparison (0 of 125 control copies counted): not yet replayed, since its CCDs (about 300) are not in the local cache;
\item the survey's known-object audit of its registry: the same 20 matches (19 from the first audit, one found later by a check made independently), and nothing else.
\end{enumerate}

\subsection{Identity of results across machines}\label{sec:identity}
\begin{figure}[tb]
\centering\includegraphics[width=\textwidth]{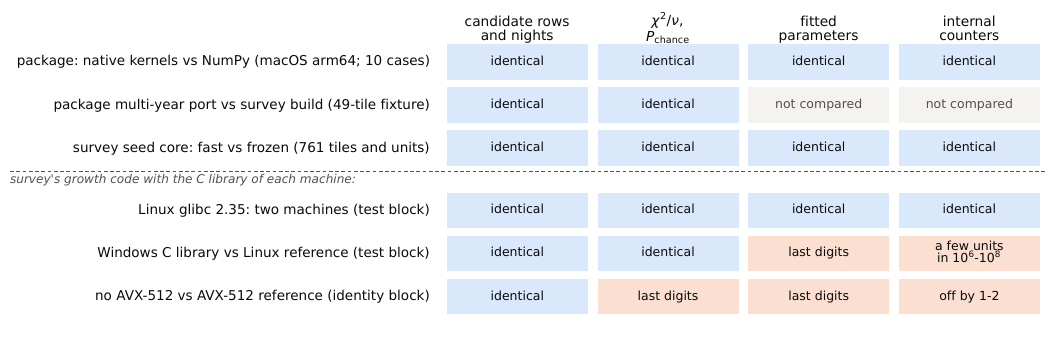}
\caption{Which outputs agree bit for bit. Above the dashed line, comparisons of the package and of the survey's seed core; below it, the survey's growth code built against the C mathematics library of each machine. Columns: the candidate rows and nights, the scores of the final rule, the fitted parameters and the internal counters of the growth. Blue: identical; orange: what differs and by how much; grey: not compared. Sources: the package's benchmark (ten cases) and multi-year fixture, and the survey's run logs of 2026 November 16--20.\label{fig:identity}}
\end{figure}

A frozen rule is only frozen if its implementation returns the same answer wherever it runs. The package's benchmark compares ten offline cases bit for bit with golden files (Section~\ref{sec:perf}). The golden files are macOS arm64 outputs, and Linux x86 does not reproduce them bit for bit, with or without the native kernels (which agree with each other there): at commit fbe6847 the links, detections and precovery candidates are the same, link rms values differ by up to $2\times10^{-6}$ (relative), the poorly constrained fit of the 2014~QX$_{441}$ arc stops 0.006$\sigma$ away (0.0004$\sigma$ for the two-season fit), and two tied precovery candidates of 69 come out in swapped order. Results that must be identical across platforms therefore rest on the multi-year kernel; the multi-year port agrees with the survey's portable build to the last bit on its fixture, and the seeded recovery on its test catalogue. In the survey's own runs, the faster seed core returned byte-identical seed tables to the frozen one on 11 \nscdr\ tiles, 24 tiles of the 2020--2026 extraction and 726 \nscdr\ units. The C-library build did not travel: Windows machines and the Linux reference returned identical candidate lists but parameters differing at $10^{-13}$--$10^{-9}$; under WSL the output was byte-identical with one C-library version and differed in three counters with another; and on 2026 November 20 two machines without AVX-512 matched the AVX-512 reference in candidate rows on an identity block but not in the last digits of the fits or in growth counters, so that membership could differ at a gate edge on other blocks. This is why the packaged growth kernel uses a portable mathematics library, and why a frozen run is split only across machines that pass an identity block first. Figure~\ref{fig:identity} summarises these comparisons.

\subsection{Further offline measurements}\label{sec:newmeas}
The following were measured with the packaged code at commit 4e090e3 on the fixtures of the validation (offline, static veto off), after the report of Section~\ref{sec:recall}.

\begin{figure}[tb]
\centering\includegraphics[width=\textwidth]{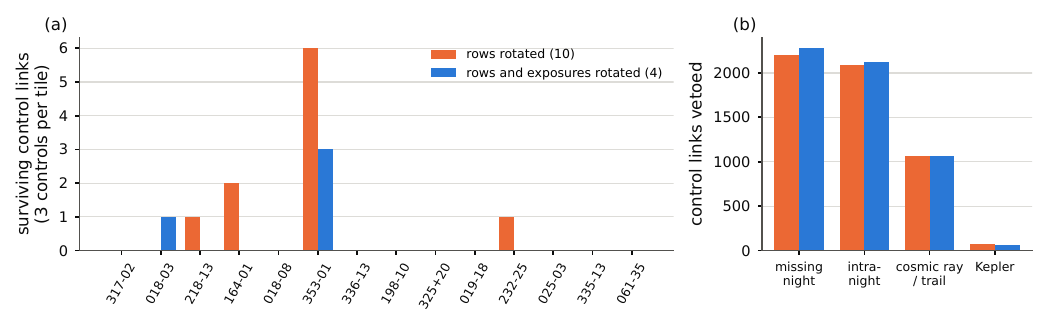}
\caption{The rotation control of the offline validation, with every row linked as a DECam row as in the report of November 20. (a) Surviving control links per tile (three controls each) when only the single-night objects are rotated and when each night's exposure centres are rotated with them. (b) Control links removed by each veto in the two versions (a link can be removed by several).\label{fig:fairctl}}
\end{figure}

\emph{A control that also moves the exposures.} The rotation control of Section~\ref{sec:falselinks} rotates the single-night objects of each night but leaves the exposure table in place, so the missing-night and intra-night vetoes look for confirming detections on the unrotated footprints. Rotating the centres of each night's exposures by the same angle as its objects, with the same 42 controls and seeds and every row linked as a DECam row (as in the report of November 20), leaves the same 2759 links and 4 survivors instead of 10 (0.10 against 0.25 per deg$^2$), none with five or more nights; the missing-night veto removes 2278 links instead of 2198. The cosmic-ray veto, which compares each detection with its own exposure, is unchanged (1069 in both). The rows-only rotation therefore overstates the chance survivors in this sample (Figure~\ref{fig:fairctl}).

\emph{Recall against the number of nights.} Each linkable known object of the validation tiles was cut back to its first $k$ catalogue nights, $k$ from 4 to all, in two ways: removing only its own detections on the later nights (detections the catalogue lost), or removing every row and exposure of those nights (nights not observed). Binned by the nights left after the catalogue cuts (64 trials of 15 objects; trials of one object are not independent), the second gives links for 10 of 17 trials at four nights and survivors for 7; 10 and 6 of 14 at five; 10 and 7 of 13 at six or seven; 13 and 9 of 13 at eight or more. With the detections removed and the nights kept, the missing-night veto removes 7 of the 10 four-night links and 3 survive, as it should when an object is absent where it was expected.

\begin{figure}[tb]
\centering\includegraphics[width=\textwidth]{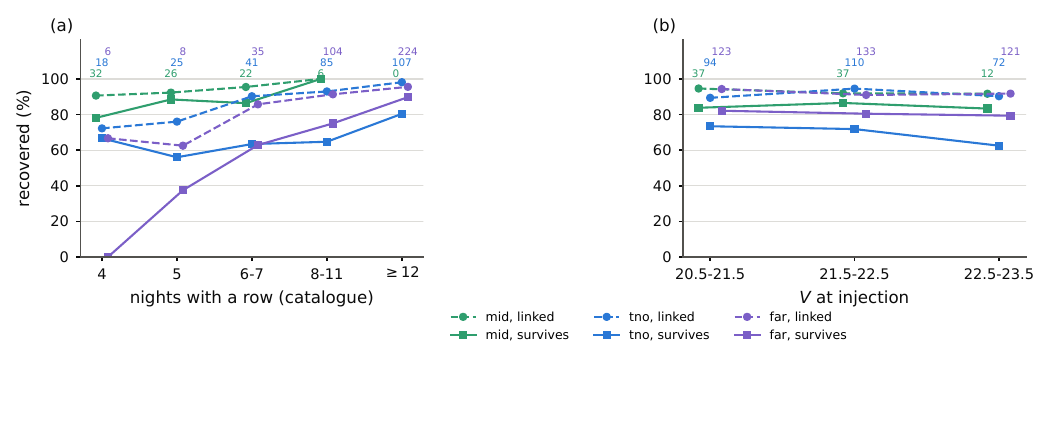}
\caption{Synthetic bound movers on two-body orbits injected into the real rows of the 14 validation tiles, linked and vetted offline with the mid (15--30~au), tno (30--150~au) and far (80--300~au) presets; only objects with a linkable pattern of nights (86, 276 and 377). (a) Linked (dashed) and surviving (solid) fraction by the number of nights with a row; (b) by the injected $V$. Numbers above the panels are the objects per bin; bins with fewer than five are not drawn. The far preset asks for five nights, hence no survivor at four.\label{fig:inject}}
\end{figure}

\emph{Injections per preset.} Bound two-body orbits, propagated with the observer's position rather than with the linker's motion model, were placed in the core of each of the 14 tiles at the time of a random night with exposures, 30 per tile and preset, with $V=20.5$--23.5 and the distance range of the preset (15--30~au for mid, 30--150~au for tno, 80--300~au for far). Every exposure whose centre is within $1\fdg05$ of the object received a single-night row with probability $0.9/\{1+\exp[(m-m_{95})/0.2]\}$, with the exposure's seeing as its FWHM and $0\farcs1$ of noise; the rows were added to the real rows of the tile and the tile was linked and vetted with the preset. Of the objects with a linkable pattern of nights (four nights, three within the preset's seed window), the mid preset links 80 of 86 and keeps 73 (85\%), the tno preset links 253 of 276 and keeps 193 (70\%), and the far preset links 348 of 377 and keeps 304 (81\%; it asks for five nights). In tno mode the losses after linking are the missing-night veto (38) and the Kepler veto (20), and 28 of the 253 links hold at least one row that is not the object; at four or five nights the tno preset keeps 26 of 43 (Figure~\ref{fig:inject}). These injections test the linker and the offline vetoes on real backgrounds, but not the catalogue: the rows are placed at the predicted positions with an idealised detection probability, and the static veto, which needs the network, is off.

\emph{The mid and far presets on real objects.} With the mid preset, 2013~NL$_{24}$ (25~au, five nights) is linked and survives in its tile. With the far preset, Eris (15 nights) and Gonggong in one tile (10 nights in the link) are linked and survive, the only survivors of their tiles; in the other tile Gonggong is linked on eight nights and vetoed by the Kepler test, as it is in the tno preset (Table~\ref{tab:recall}).

\emph{Precovery from shifted arcs.} The 12-day arc of 2014~QX$_{441}$ was shifted rigidly by 20--$60''$ per axis ten times, refitted, sampled and searched in the catalogue tiles of the fixtures (eight or nine exposures each); two shifts needed tiles outside the fixtures. The eight that ran returned 41--68 single-detection candidates each and no group of two or more detections consistent with one orbit, against two such groups for the true arc; twice a single candidate was a detection of the real object. Single catalogue points inside a short-arc cloud are therefore common, and only groups carry information. The second object, 2011~MV$_{11}$, could not be tested offline: every shifted cloud reached tiles outside the fixtures.

\subsection{Measurements not yet made}\label{sec:planned}\label{sec:heldout}
The following have not been made with the packaged code, and the numbers above should not be read as covering them. Each needs only public data and designated objects, but each needs data beyond the fixtures.
\begin{itemize}
\item \emph{False-positive rate and recall of \cmd{extend}.} The arc extension is validated on one object (Section~\ref{sec:extval}). How often it returns \texttt{consistent} on control arcs (real short arcs of designated objects with shifted epochs and mirrored motion), and how often it extends the arcs of twenty or more designated objects of different distances and arc lengths, is not known; it needs archival images of several archives for every arc.
\item \emph{Near mode on real data.} The near mode has no regenerable recall on designated objects (for example C/2014~UN$_{271}$); it reads $2\fdg5$ of catalogue around the tile, which the fixtures do not hold.
\item \emph{Held-out shape and near-mode rules.} The point-source window of forced measurements and the near-mode rules have no held-out measurement of recall or control survival; the cosmic-ray thresholds have the split-sample test of Section~\ref{sec:vet}, and the multi-year and recovery rules a held-out test \citep{cerati2026survey}.
\item \emph{Precovery false rate.} The shifted-arc test of Section~\ref{sec:newmeas} covers one object; a rate needs more objects and the catalogue tiles their shifted clouds reach.
\item \emph{Unused-exposure test.} The packaged \cmd{unused} has not been run on the survey's 30 designated truth objects; its pass rate and its control rate with this code are unknown, and its pass rule was fixed post hoc.
\end{itemize}

\section{Performance}\label{sec:perf}\label{sec:limits_perf}

\begin{figure}[tb]
\centering\includegraphics[width=\textwidth]{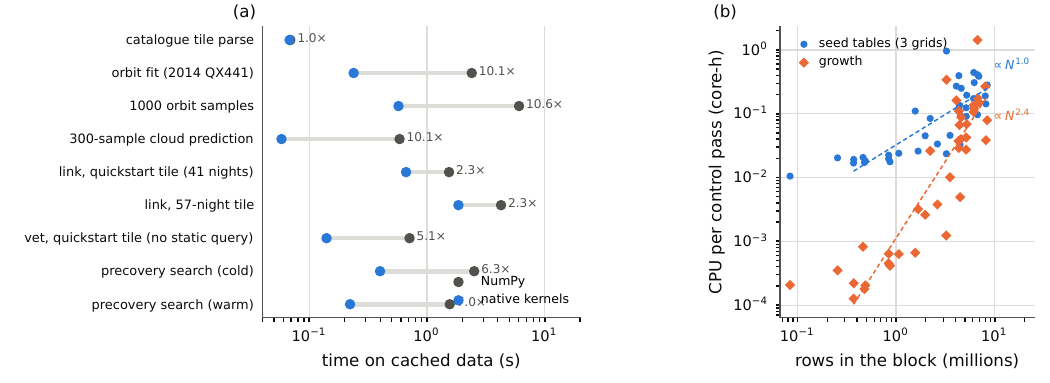}
\caption{(a) Timings of the package's benchmark (Table~\ref{tab:perf}) with NumPy only and with the native kernels, and the speed-up; in both columns every output is identical to the golden files. (b) CPU of the multi-year stages for one shifted-sky pass of a block in the survey's production, against the catalogue rows of the block, on the Linux machine (39 blocks; the Windows machines did not log the CPU of child processes): seed tables over the three grids, and growth. Dashed: power-law fits above 0.3 million rows.\label{fig:perf}}
\end{figure}

The search is bound by the shared public services, not by computation: the catalogue query of a tile and the per-detection static check take tens of seconds per tile and the services are spaced deliberately. Measured from an empty cache on five adjacent tiles around the quickstart tile (6900--12{,}800 detections, 13--57 nights), \cmd{run} (catalogue, exposure list, static check; no identification) took 22--53~s, of which the services took 17--41~s per tile (median 31~s; wall time from an empty cache minus wall time with every answer cached; 2026 November 26, from a home connection in Italy). Denser tiles and busier services take longer; the survey saw up to about 200~s per tile\est. Computation per tile is small (Table~\ref{tab:perf}, Figure~\ref{fig:perf}a). On the 57-night tile, random subsets of 25--100\% of the rows (3170--12{,}759 detections) link in 0.83--4.27~s with NumPy and 0.63--1.88~s with the native kernels, about as $N^{1.2}$ and $N^{0.8}$ over this range; the first 10--40 of its nights (3084--8604 detections) take 1.68--3.43~s and 0.64--1.45~s. The $3\times3$ block around the quickstart tile (58{,}620 detections, 77 nights) links in 20.6~s with NumPy and 10.9~s with the native kernels, with a peak resident memory of 0.46~GB in both cases (whole process, data included; the same links in both). On synthetic tiles at Rubin-like densities the default linker needs more than 600~s per tile above about 300 detections per deg$^2$ per visit, and the dense linker much less (repository document \texttt{docs/RUBIN.md}). The multi-year stages grow faster than linearly with the rows of a block: on the survey's production, the CPU of the growth rises about as the 2.4th power of the rows over 0.3--8 million rows (Figure~\ref{fig:perf}b, an empirical description of that range). A survey of many tiles is run by processing tiles in parallel on several machines with one process per service; the survey's multi-year production over 165 blocks (28{,}854 tiles, 203 million rows) took about 157 core-hours\est, 44 of them measured on Linux.

\begin{deluxetable}{lcc}
\tabletypesize{\scriptsize}
\tablecaption{Timings on cached data\label{tab:perf}}
\tablehead{\colhead{Operation} & \colhead{NumPy (s)} & \colhead{With native kernels (s)}}
\startdata
catalogue tile parse & 0.069 & 0.068 \\
orbit fit (2014 QX$_{441}$) & 2.40 & 0.238 \\
1000 orbit samples & 6.06 & 0.572 \\
300-sample cloud prediction & 0.585 & 0.058 \\
link, quickstart tile (41 nights) & 1.54 & 0.664 \\
link, 57-night tile & 4.26 & 1.85 \\
vet, quickstart tile (no static query) & 0.711 & 0.140 \\
precovery search (cold / warm) & 2.52 / 1.56 & 0.399 / 0.222 \\
link, 57-night tile, 25\%--100\% of rows & 0.83--4.27 & 0.63--1.88 \\
link, $3\times3$ block (58{,}620 rows) & 20.6 & 10.9 \\
peak memory, $3\times3$ block & 0.46~GB & 0.46~GB \\
\enddata
\tablecomments{\texttt{benchmarks/run.py -r 3} (best of three in both columns) at commit fbe6847, 2026 November 26, Apple M4 Pro (macOS), Python 3.13.5, NumPy 2.5.4, SciPy 1.18.1, Astropy 8.0.2, native module rebuilt at that commit; every output identical to the golden files in both columns. The last three rows: one run, one process per case on the benchmark's tiles (row subsets drawn at random with a fixed seed) and \cmd{link --blocks 3} on cached data; memory is the peak resident set of the process. Linux timings: Table~\ref{tab:perflinux}.}
\end{deluxetable}

\begin{deluxetable}{lcc}
\tabletypesize{\scriptsize}
\tablecaption{Timings on Linux x86, on a loaded machine\label{tab:perflinux}}
\tablehead{\colhead{Operation} & \colhead{NumPy (s)} & \colhead{With native kernels (s)}}
\startdata
catalogue tile parse & 0.213 & 0.282 \\
orbit fit (2014 QX$_{441}$) & 14.6 & 1.79 \\
1000 orbit samples & 34.4 & 3.96 \\
300-sample cloud prediction & 3.60 & 0.639 \\
link, quickstart tile (41 nights) & 6.78 & 2.53 \\
link, 57-night tile & 20.7 & 7.02 \\
vet, quickstart tile (no static query) & 3.79 & 0.668 \\
precovery search (cold, warm) & 13.6, 8.59 & 2.07, 1.60 \\
link, $3\times3$ block (58{,}620 rows) & 91.7 & 36.7 \\
peak memory, $3\times3$ block & 0.44~GB & 0.44~GB \\
\enddata
\tablecomments{Same commit, cases and native-module source as Table~\ref{tab:perf}, module built on the machine; 2026 November 26, Intel i9-10900KF (10 cores, 20 threads) under WSL2 Ubuntu 24.04, Python 3.12.3, NumPy 2.5.5 (OpenBLAS), SciPy 1.18.1, Astropy 8.0.3; best of three, process at nice 10 with one BLAS thread and four native threads. Other jobs kept the load average at 17 throughout, so these times are upper bounds for this machine, not a comparison of processors. The block row is one run with default thread settings. Outputs differ from the macOS golden files in the last digits (Section~\ref{sec:identity}).}
\end{deluxetable}

Speed work on the survey's own chains used the same rule as the package: profile, change, and check that the outputs are identical before scaling. The anchor linker of the dense mode now runs 4.3 times less CPU on 16 crowded tiles with the same links in the same order (2.64 million seeds compared). In the HSC reduction, a NumPy shifted-OR replacement of a SciPy binary dilation gave identical masks on one CCD and cut that step from 0.071~s to 0.0057~s; the profile shows that filtering, cosmic-ray cleaning and background dominate (Section~\ref{sec:hsc}).

\section{Limitations}\label{sec:limits}

\emph{Depth and cadence.} \nscdr\ single exposures reach about $V=23$--23.5, and a tile needs at least four nights with the mover in the catalogue, three within 40~days; the multi-year rule needs seven nights over more than 183~days. Four-night links are mostly chance alignments; five or more nights are much more reliable. \nscdr\ ends in 2019, and it lacks detections that the Community Pipeline flagged as transients (Section~\ref{sec:code7}).

\emph{Calibration on the same population.} The cosmic-ray, point-source and near-mode thresholds were calibrated on known objects of the same survey, and in one case on candidates, and the recall benchmark draws on the same population; an independent held-out measurement exists for the multi-year and recovery rules (in the survey paper), and the cosmic-ray thresholds carry over between two halves of the known objects (Section~\ref{sec:vet}), but not for the other thresholds. The pass rule of the unused-exposure test was fixed post hoc.

\emph{Small validation samples.} The offline recall rests on 18 object--tile pairs and the arc extension on one object; percentages carry wide binomial errors. The near mode has no regenerable recall on real data yet; the far preset is tested on two designated objects and the mid, tno and far presets on injected two-body orbits (Section~\ref{sec:newmeas}).

\emph{Uncertainties.} The internal sampled uncertainties are calibrated for single-season arcs and too narrow for multi-year arcs, for which Find\_Orb gives calibrated ones from two seasons on, while on arcs of a season or less it often finds no orbit or a wrong one with its default settings (Section~\ref{sec:calib}, Figure~\ref{fig:arclength}); \cmd{fit} switches to it by itself from two seasons when Find\_Orb is installed, while the other commands use the backend they are given. The internal two-body fit is good to about $0\farcs1$ for TNOs over a few years and worse for Centaurs or near a giant planet, where the Find\_Orb backend should be used. Orbits and classes from arcs of days can rest on a single row (Section~\ref{sec:mba}).

\emph{Confirmation.} No false-positive rate has been measured for \cmd{extend} with this code; the second forced pass is not independent of the fit. Catalogue precovery alone is not sufficient evidence, and line-of-variations searches from arcs of a few days run at the chance rate.

\emph{Coverage bookkeeping.} Dense tiles and blocks are skipped and recorded as \texttt{not\_searched} (\texttt{tiles\_left\_out} for blocks), so that a searched-area figure can be computed from the outputs. Memory of the main-belt linker grows with same-night row pairs; five dense tiles were not covered.

\emph{Robustness.} The code depends on shared services that fail. A truncated answer is retried and then reported as an error; cache files are written atomically and Gaia, CCD and site answers are checked before caching; a request has a wall-clock limit per attempt and in total, after which the command exits with code~3 naming the host; a certificate failure stops at once. Linking and vetting take the station of each \nscdr\ row (Section~\ref{sec:input}); a detection table from a source plugin carries one site per run unless it gives a station per row, and the ADES export uses the right station per measurement.

\emph{Reproducibility.} The offline validation and the timing benchmark need the fixture bundles of the Zenodo archive (doi:10.5281/zenodo.24568670); without them the tests that use them are skipped. The offline suite runs in continuous integration on Linux with Python 3.10 and 3.12 (macOS on request). At commit 3634a2a the 3.10 jobs failed on an archive date string with a fraction length that Python 3.10 does not parse, fixed since; at commit fbe6847 (ed28141 for the last fix of one test) the suite passes locally with Python 3.10.12 (Ubuntu 22.04, no fixtures and no optional extras, as in continuous integration), 3.12.3 (Ubuntu 24.04 under WSL2, likewise) and 3.13.5 (macOS arm64, with fixtures, native kernels, photutils and REBOUND). With the fixtures on Linux x86, 246 tests pass and the two offline replays of the arc-extension benchmark fail: the replay finds its recorded SSOIS answers by a hash of the orbital elements written to seven decimals, the Linux fit differs in those digits, and the replay then asks for the network. That replay is therefore reproducible on macOS arm64 only, until it is keyed less strictly. At commit 91f9162 the offline suite passes on macOS arm64 with fixtures, with the native kernels (264 tests passed, 10 skipped) and without them (all tests pass; network tests deselected in both). Bit-identity holds across platforms for the multi-year kernel and on macOS arm64 for the other kernels (Section~\ref{sec:design}).

\section{Availability}\label{sec:avail}
\os\ is written in Python with optional Rust kernels and is distributed under the BSD 3-Clause licence (the optional REBOUND extra is GPL). The code is available at \repourl. This paper describes version 0.1.0, tagged \texttt{v0.1.0} in the repository (commit 68e5297 of 2026 December 1). The release commit changes only the citation metadata and the documentation of commit 2f5462a of the same day; the core is that of 91f9162 of November 30, and the later commits change only the ephemeris of the \texttt{satellites} plugin, its test and the README. Version 0.1.0 includes the work after commit ed28141 of November 26 (\cmd{blindcheck}, the \texttt{satellites} plugin, stations per \nscdr\ row, unbound fits, Find\_Orb by default for arcs of two seasons or more). The test of the plugin on the moons of Jupiter (Section~\ref{sec:agents}) was made with the plugin as it was at commit 48b32bf, before the faster ephemeris. The measurements of Section~\ref{sec:perf} and of the external backends were made at fbe6847, whose source code is that of ed28141, and those of Section~\ref{sec:newmeas} at 4e090e3; at 91f9162 the ten benchmark outputs are still identical to the golden files with and without the native kernels, and the offline validation report is that regenerated at 6862af1, whose validation code is the same. The version described here is archived on Zenodo under doi:10.5281/zenodo.24568670 \citep{orbitsiftzenodo}. The validation report, the fixture bundles and the scripts that regenerate every table of Section~\ref{sec:validation} up to Section~\ref{sec:extval} are in the same repository and in the Zenodo archive of the release (doi:10.5281/zenodo.24568670); the measurements of Sections~\ref{sec:retro}--\ref{sec:identity} were made with the survey's code and their result files are available on request.

\begin{acknowledgments}
I thank Bill Gray for Find\_Orb and Hanno Rein and collaborators for REBOUND.
This research uses services or data provided by the Astro Data Lab, which is part of the Community Science and Data Center (CSDC) Program of NSF NOIRLab. NOIRLab is operated by the Association of Universities for Research in Astronomy (AURA), Inc.\ under a cooperative agreement with the U.S.\ National Science Foundation.

This research draws upon DECam data as distributed by the Astro Data Archive at NSF NOIRLab. NOIRLab is managed by the Association of Universities for Research in Astronomy (AURA) under a cooperative agreement with the U.S.\ National Science Foundation. This project used data obtained with the Dark Energy Camera (DECam), which was constructed by the Dark Energy Survey (DES) collaboration. Funding for the DES Projects has been provided by the US Department of Energy, the US National Science Foundation, the Ministry of Science and Education of Spain, the Science and Technology Facilities Council of the United Kingdom, the Higher Education Funding Council for England, the National Center for Supercomputing Applications at the University of Illinois at Urbana-Champaign, the Kavli Institute for Cosmological Physics at the University of Chicago, Center for Cosmology and Astro-Particle Physics at the Ohio State University, the Mitchell Institute for Fundamental Physics and Astronomy at Texas A\&M University, Financiadora de Estudos e Projetos, Funda\c{c}\~ao Carlos Chagas Filho de Amparo \`a Pesquisa do Estado do Rio de Janeiro, Conselho Nacional de Desenvolvimento Cient\'ifico e Tecnol\'ogico and the Minist\'erio da Ci\^encia, Tecnologia e Inova\c{c}\~ao, the Deutsche Forschungsgemeinschaft and the Collaborating Institutions in the Dark Energy Survey. The Collaborating Institutions are Argonne National Laboratory, the University of California at Santa Cruz, the University of Cambridge, Centro de Investigaciones En\'ergeticas, Medioambientales y Tecnol\'ogicas--Madrid, the University of Chicago, University College London, the DES-Brazil Consortium, the University of Edinburgh, the Eidgen\"ossische Technische Hochschule (ETH) Z\"urich, Fermi National Accelerator Laboratory, the University of Illinois at Urbana-Champaign, the Institut de Ci\`encies de l'Espai (IEEC/CSIC), the Institut de F\'isica d'Altes Energies, Lawrence Berkeley National Laboratory, the Ludwig-Maximilians Universit\"at M\"unchen and the associated Excellence Cluster Universe, the University of Michigan, NSF NOIRLab, the University of Nottingham, the Ohio State University, the OzDES Membership Consortium, the University of Pennsylvania, the University of Portsmouth, SLAC National Accelerator Laboratory, Stanford University, the University of Sussex, and Texas A\&M University.
Based on observations at NSF Cerro Tololo Inter-American Observatory, a program of NOIRLab (NOIRLab Prop.\ IDs of the DECam frames measured in Section~\ref{sec:validation}: 2013A-0724 and 2013B-0536, PI Allen; 2014A-0608, PI Forster; 2014B-0404, PI Schlegel; 2015A-0163, PI Grillmair; 2015A-0610, PI Fuentes; 2015A-0620 and 2016A-0004, PI Bonaca; 2015B-0307, PI Tucker; 2016A-0189, PI Rest; 2016A-0190, PI Dey; 2019A-0305, PI Drlica-Wagner), which is managed by the Association of Universities for Research in Astronomy (AURA) under a cooperative agreement with the U.S.\ National Science Foundation. Raw imaging data were processed with the DECam Community Pipeline \citep{valdes2014}.

The Legacy Surveys consist of three individual and complementary projects: the Dark Energy Camera Legacy Survey (DECaLS; Proposal ID \#2014B-0404; PIs: David Schlegel and Arjun Dey), the Beijing-Arizona Sky Survey (BASS; NOAO Prop.\ ID \#2015A-0801; PIs: Zhou Xu and Xiaohui Fan), and the Mayall z-band Legacy Survey (MzLS; Prop.\ ID \#2016A-0453; PI: Arjun Dey). DECaLS, BASS and MzLS together include data obtained, respectively, at the Blanco telescope, Cerro Tololo Inter-American Observatory, NSF's NOIRLab; the Bok telescope, Steward Observatory, University of Arizona; and the Mayall telescope, Kitt Peak National Observatory, NOIRLab. Pipeline processing and analyses of the data were supported by NOIRLab and the Lawrence Berkeley National Laboratory (LBNL). The Legacy Surveys project is honored to be permitted to conduct astronomical research on I'oligam Du'ag (Kitt Peak), a mountain with particular significance to the Tohono O'odham Nation. NOIRLab is operated by the Association of Universities for Research in Astronomy (AURA) under a cooperative agreement with the National Science Foundation. LBNL is managed by the Regents of the University of California under contract to the U.S.\ Department of Energy. BASS is a key project of the Telescope Access Program (TAP), which has been funded by the National Astronomical Observatories of China, the Chinese Academy of Sciences (the Strategic Priority Research Program ``The Emergence of Cosmological Structures'' Grant \#XDB09000000), and the Special Fund for Astronomy from the Ministry of Finance. The BASS is also supported by the External Cooperation Program of Chinese Academy of Sciences (Grant \#114A11KYSB20160057), and Chinese National Natural Science Foundation (Grant \#12120101003, \#11433005). The Legacy Survey team makes use of data products from the Near-Earth Object Wide-field Infrared Survey Explorer (NEOWISE), which is a project of the Jet Propulsion Laboratory/California Institute of Technology. NEOWISE is funded by the National Aeronautics and Space Administration. The Legacy Surveys imaging of the DESI footprint is supported by the Director, Office of Science, Office of High Energy Physics of the U.S.\ Department of Energy under Contract No.\ DE-AC02-05CH11231, by the National Energy Research Scientific Computing Center, a DOE Office of Science User Facility under the same contract; and by the U.S.\ National Science Foundation, Division of Astronomical Sciences under Contract No.\ AST-0950945 to NOAO.

This work has made use of data from the European Space Agency (ESA) mission {\it Gaia} (\url{https://www.cosmos.esa.int/gaia}), processed by the {\it Gaia} Data Processing and Analysis Consortium (DPAC, \url{https://www.cosmos.esa.int/web/gaia/dpac/consortium}). Funding for the DPAC has been provided by national institutions, in particular the institutions participating in the {\it Gaia} Multilateral Agreement.
This research has made use of data and services provided by the International Astronomical Union's Minor Planet Center, and of the JPL Horizons and Small-Body Database services.

Based on observations collected at the European Southern Observatory under ESO programmes 177.A-3016 and 177.A-3011, obtained from the ESO Science Archive Facility. This research used the facilities of the Canadian Astronomy Data Centre operated by the National Research Council of Canada with the support of the Canadian Space Agency. Based on observations obtained at the Canada-France-Hawai\okina i Telescope (CFHT) which is operated by the National Research Council of Canada, the Institut National des Sciences de l'Univers of the Centre National de la Recherche Scientifique of France, and the University of Hawai\okina i. CFHT is located on Maunakea on Hawai\okina i Island, a mountain of considerable cultural, natural, and ecological significance. Maunakea is a sacred site to Native Hawaiians, also known as K\={a}naka \okina\={O}iwi. I would like to thank the Canada-France-Hawai\okina i Telescope (CFHT) Operations and Software Groups for their contributions and diligence in maintaining observatory operations; the CFHT Astronomy Group for their observation coordination and data acquisition efforts; and the CFHT Finance \& Administration Group for their contributions to the management and administration of the observatory. Based on observations obtained with MegaPrime/MegaCam, a joint project of CFHT and CEA/DAPNIA. This work is based in part on data products produced at TERAPIX and the Canadian Astronomy Data Centre as part of the Canada-France-Hawai\okina i Telescope Legacy Survey, a collaborative project of NRC and CNRS.

This research is based in part on data collected at the Subaru Telescope, which is operated by the National Astronomical Observatory of Japan. I am honored and grateful for the opportunity of observing the Universe from Maunakea, which has the cultural, historical, and natural significance in Hawaii. Based in part on data collected at Subaru Telescope and obtained from the SMOKA, which is operated by the Astronomy Data Center, National Astronomical Observatory of Japan \citep{baba2002}. HSC is described by \citet{miyazaki2018}.

\emph{Use of AI.} The architecture of the software was conceived by me. The code, the analyses and the text were assisted by an AI coding agent, Claude Code (Anthropic), under my direction; I decided the questions and the tests and approved the rules. I read all of the code and all of the text of this version myself, and I take responsibility for them.
\end{acknowledgments}

\facilities{Blanco (DECam), Mayall (Mosaic-3), Bok (90Prime), CFHT (MegaCam), VST (OmegaCAM), Subaru (HSC), Astro Data Lab, CADC}
\software{Astropy \citep{astropy2022}, NumPy \citep{harris2020}, SciPy \citep{virtanen2020}, jplephem, Find\_Orb \citep{findorb}, REBOUND \citep{rein2012,rein2015,rein2019,reinspiegel2015}, photutils \citep{photutils}, SkyBoT \citep{berthier2006}}

\clearpage
\bibliographystyle{aasjournalv7}
\bibliography{refs,refs_compare}

\end{document}